\pdfoutput=1
\documentclass[lettersize,journal]{IEEEtran}
\usepackage{amsmath,amsfonts}
\usepackage{algorithmic}
\usepackage{algorithm}
\usepackage{array}
\usepackage[caption=false,font=normalsize,labelfont=sf,textfont=sf]{subfig}
\usepackage{textcomp}
\usepackage{stfloats}
\usepackage{url}
\usepackage{verbatim}
\usepackage{graphicx}
\usepackage{cite}
\usepackage[most]{tcolorbox}
\usepackage{tabularx}
\usepackage{booktabs}
\usepackage{multirow}
\usepackage{float}
\usepackage{xcolor}
\usepackage{enumitem}
\usepackage[hidelinks]{hyperref}

\tcbset{
  enhanced, breakable,
  before skip=6pt plus 2pt minus 1pt,
  after  skip=6pt plus 2pt minus 1pt,
  colback=gray!10, colframe=black!75,
  boxrule=0.5pt, arc=3pt,
  left=4pt, right=4pt, top=2pt, bottom=2pt,
  width=\columnwidth
}
\begin{document}

\title{P\textsuperscript{3}GPT: A Dynamic Penetration Path Planning Framework for Cybersecurity Assessment \\ Driven by LLMs}

\author{Zhuocheng~Yu, Jiawei~Zhang, Weihong~Han, Yangyang~Mei and Fengwei~Zhang, \IEEEmembership{Senior Member,~IEEE}
        
\thanks{This paper has been accepted for publication in \textit{IEEE Transactions on Dependable and Secure Computing} (DOI: \href{https://doi.org/10.1109/TDSC.2026.3756222}{10.1109/TDSC.2026.3756222}). \copyright~2026 IEEE. Personal use of this material is permitted. Permission from IEEE must be obtained for all other uses, in any current or future media, including reprinting/republishing this material for advertising or promotional purposes, creating new collective works, for resale or redistribution to servers or lists, or reuse of any copyrighted component of this work in other works.}
\thanks{We would like to thank the anonymous reviewers and COMPASS members for their insightful comments. This work is supported by the Major Key Project of PCL (Grant No.PCL2025A16-4). The work was done at COMPASS lab, Southern University of Science and Technology, China and Pengcheng Laboratory, China. (Corresponding authors: Jiawei Zhang, Yangyang Mei and Fengwei Zhang.)}
\thanks{Zhuocheng~Yu is with the Department of Computer Science and Engineering, Southern University of Science and Technology, Shenzhen 518055, China, also with the Department of New Networks, Pengcheng Laboratory, Shenzhen 518000, China, and also with the Guangdong Provincial Research Center of Trusted Intelligent Computing Engineering Technology, Southern University of Science and Technology, Shenzhen 518055, China.}
\thanks{Jiawei~Zhang and Yangyang~Mei are with the Department of New Networks, Pengcheng Laboratory, Shenzhen, 518000, China.}
\thanks{Weihong~Han is with the Vernal Institute, China Electronics Corporation, Beijing, China.}
\thanks{Fengwei~Zhang is with the Department of Computer Science and Engineering, Southern University of Science and Technology, Shenzhen 518055, China, and also with the Guangdong Provincial Research Center of Trusted Intelligent Computing Engineering Technology, Southern University of Science and Technology, Shenzhen 518055, China.}
}

\markboth{Accepted by IEEE Transactions on Dependable and Secure Computing, DOI: 10.1109/TDSC.2026.3756222}%
{Yu \MakeLowercase{\textit{et al.}}: P\textsuperscript{3}GPT: A Dynamic Penetration Path Planning Framework for Cybersecurity Assessment Driven by LLMs}


\maketitle

\begin{abstract}

With the growing scale and complexity of modern network systems, ensuring cybersecurity has become an increasingly formidable challenge. Penetration testing path planning is a core component of penetration testing, which is the most widely adopted approach for proactively identifying threats and assessing system security. However, traditional methods suffer from limited adaptability, poor interpretability, and weak generalization, restricting their practical applicability. We propose P\textsuperscript{3}GPT, which autonomously plans penetration testing paths by leveraging LLMs' reasoning and global perception capabilities. P\textsuperscript{3}GPT integrates a structured workflow, a tailored vulnerability exploitation agent, and a dynamic feedback mechanism to emulate human decision-making, and further performs cybersecurity assessment based on actual exploitation histories. Experiments across multiple real-world scenarios show that P\textsuperscript{3}GPT achieves assessment results close to those of human experts while requiring only 4.436\% of the time and 0.283\% of the monetary cost. Overall, P\textsuperscript{3}GPT provides an efficient, scalable, and practical solution for penetration testing path planning and security assessment in modern network systems.

\end{abstract}


\section{Introduction}
\IEEEPARstart{A}{s} network information technologies continue to evolve, modern network systems are becoming increasingly complex and larger in scale. Consequently, ensuring cybersecurity has emerged as a formidable and urgent challenge \cite{ref1,ref2}. Traditional network defense mechanisms—such as intrusion detection systems \cite{ref3,ref4}, malware detection systems \cite{ref5,ref6}, and traffic monitoring tools \cite{ref7,ref8} primarily focus on identifying and intercepting threats. These approaches are inherently passive, as they only respond after a threat has been detected. However, with the continuous advancement of cyberattack techniques, passive defenses are often insufficient for effectively mitigating emerging threats \cite{ref9}.

Penetration testing is a widely adopted proactive offensive technique for assessing the security of network systems. It involves determining a penetration testing path through a series of reconnaissance activities, exploiting identified vulnerabilities, and reporting the outcomes \cite{ref10,ref11,ref12}. However, penetration testing remains a complex and labor-intensive task that heavily depends on manual effort and expert knowledge. As penetration testing requires highly skilled cybersecurity professionals with extensive experience, traditional approaches are increasingly inadequate for meeting the growing need for efficient and scalable cybersecurity assessments in the face of rapidly escalating cyber threats \cite{ref13}.

Automated penetration testing techniques seek to enhance the efficiency and scalability of the penetration testing process by reducing reliance on manual effort. These techniques can autonomously analyze target systems, identify vulnerable nodes, and uncover potential attack paths within network environments. Among them, automated penetration testing path planning constitutes a fundamental and critical component, serving as a prerequisite for subsequent exploitation and security assessment and drawing significant attention from researchers \cite{ref14}.

A penetration testing path is defined as the complete sequence of actions initiated from the initial entry point, in which multiple security vulnerabilities are exploited in combination to ultimately compromise the target asset \cite{ref15}. A representative penetration testing path can serve as a valuable reference for cybersecurity assessment \cite{ref16,ref17}. However, traditional methods based on attack graphs and reinforcement learning are restricted to static path planning, lacking dynamic feedback mechanisms and the ability to revise plans across multiple stages, making them inadequate for modeling the complex and iterative nature of real-world penetration testing. In addition, they also exhibit limitations such as poor interpretability and limited transferability \cite{ref14,ref18}.

The revolutionary development of Large Language Models (LLMs) has demonstrated impressive performance in tasks such as intelligent question answering, text generation, and reasoning \cite{ref19,ref20,ref21}. Moreover, LLMs demonstrate strong capabilities in processing and reasoning over long-context inputs to provide valuable global insights that reflect their understanding of the environment—such as recognizing obstacles, agents, and the relative positions of goals. Leveraging these outstanding capabilities, LLMs have shown significant promise in various planning tasks and the cybersecurity field \cite{ref22,ref23,ref24,ref25,ref26,ref27,ref28}.

However, directly applying native LLMs to penetration testing path planning also introduces new challenges, including topology-aware reasoning, context retention across multi-stage interactions, domain-specific knowledge utilization, and reliable coordination across multiple modules. These challenges motivate the need for a more structured framework. To address them, we propose P\textsuperscript{3}GPT, a dynamic penetration testing path planning framework driven by large language models. By combining structured workflows with rigorous validation-and-revision mechanisms, P\textsuperscript{3}GPT minimizes manual intervention and dynamically revises penetration testing paths based on failure feedback, thereby demonstrating strong adaptability and scalability. Furthermore, its natural language interaction paradigm enhances the interpretability of the generated paths.

In summary, the main contributions of this paper are as follows:
\begin{itemize} 
    \item \textbf{Self-feedback penetration testing path planning.}\\
    We propose P\textsuperscript{3}GPT, an LLM-based automated penetration testing path planning framework for cybersecurity assessment. We develop a series of rigorous validation-and-revision mechanisms to ensure the correctness of the path and incorporate a self-feedback mechanism to dynamically revise the path, which combines historical experience to guide planning. To the best of our knowledge, we are the first to explore the use of LLMs for penetration testing path planning in cybersecurity assessment.
    
    \item \textbf{Automated vulnerability exploitation agent.}\\
    We develop an exploitation agent that integrates a tailored two-stage Retrieval-Augmented Generation (RAG) to enrich penetration testing knowledge and autonomously execute vulnerability exploitation tasks. The result of vulnerability exploitation is used to conduct penetration testing path planning and cybersecurity assessment.

    \item \textbf{Dynamic assessment method for cybersecurity.} \\
    We propose a quantifiable method to assess the security of the network system based on the penetration testing path and the exploitation history produced by the exploitation agent. This method integrates vulnerability severity, asset importance, and attack complexity to provide a comprehensive security evaluation, offering a more intuitive and holistic understanding of the system's overall security posture.

\end{itemize}

The remainder of this paper is organized as follows. Section II reviews existing methods for automated penetration testing path planning. Section III presents the motivation of this work and analyzes the challenges of applying LLMs to automated penetration testing path planning. Section IV introduces the framework design and implementation details of P\textsuperscript{3}GPT. Section V describes the experimental procedures and reports the evaluation results. Section VI discusses the limitations, practical applicability, and possible future extensions of the framework. Finally, Section VII concludes the paper.

\section{Related Work}

\begin{table*}[ht]
    \centering
    \caption{Comparison of different methods\label{table1}}
    \begin{tabular*}{\textwidth}{@{\extracolsep{\fill}}c ccc c ccc}
       \toprule
       Method & Target & Planning Method & Interactive Refinement & Self-Evolvable & Automation & Interpretability & Transferability \\
       \midrule
            MulVAL \cite{ref30} & System & Static & No & No & Yes & Yes & Yes \\
            ASGS \cite{yang} & System & Static & No & No & Yes & Yes & Yes \\
            HER-PT \cite{ref36} & System & Dynamic & No & Yes & Yes & No & No \\
            PentestGPT \cite{ref22} & Host & Dynamic & Yes & No & No & Yes & Yes\\
            P\textsuperscript{3}GPT & System & Dynamic & Yes & Yes & Yes & Yes & Yes \\
       \bottomrule
    \end{tabular*}
\end{table*}

An attack tree is a tree-structured model that represents penetration testing paths by decomposing high-level objectives into specific steps and conditions. While attack trees are concise and intuitive, their inherent acyclic structure limits their ability to model complex, cyclical attack processes \cite{ref29}. 

Attack graphs can be viewed as directed graphs that encompass multiple attack trees, offering a more effective and adaptable representation of penetration testing paths. They are constructed through step-by-step inference based on predefined rules, which provide a degree of interpretability. Several automated tools have been developed to generate attack graphs, including MulVAL \cite{ref30}, NetSPA, and TVA \cite{ref31}. However, attack graph-based approaches face significant scalability challenges: the construction of attack graphs is resource-intensive and time-consuming, and the subsequent path planning suffers from the path explosion problem. Yang et al. extend MulVAL and propose a rule-based system ``Attack Scheme Generation System (ASGS),'' which avoids the additional overhead associated with generating attack graphs \cite{yang}.

With the advancement of artificial intelligence technologies, reinforcement learning has been widely applied to penetration testing path planning. It focuses on how to guide an agent to interact with the environment that maximizes cumulative rewards and ultimately learns an optimal planning policy \cite{ref32}. Reinforcement learning (RL) formulates penetration testing path generation as a sequential decision-making problem and models it as a Markov Decision Process (MDP). Yousefi et al. first combine Q-learning and attack graphs to plan optimal penetration testing paths \cite{ref33}. Zhou et al. utilize information gained from penetration testing as a reward function in reinforcement learning and propose a new Q-learning-based method: NIG-AP \cite{ref34}.

To address the challenges posed by the vast state space and action space in large-scale network systems, which limit the performance and scalability of tabular methods such as Q-learning, Li et al. introduce deep reinforcement learning (Deep Q-Network) and incorporate domain-specific prior knowledge to accelerate model convergence \cite{ref35}. In order to address the sparse reward problem in deep reinforcement learning and further accelerate model convergence, Li et al. integrate Hindsight Experience Replay (HER) techniques into the Deep Q-Network model \cite{ref36}. 

Reinforcement learning methods train through dynamic interaction with the environment, typically requiring large amounts of training data and often exhibiting low exploration efficiency. Their performance is particularly limited when network topologies change frequently or during the early stages of training when available data is scarce \cite{ref37}. Most advanced deep reinforcement learning approaches, such as Deep Q-Networks, are unable to effectively learn and generalize over graph-structured data, which means they can only operate on static, known network systems \cite{ref38}. Furthermore, applying reinforcement learning algorithms in large-scale network scenarios incurs substantial computational and time costs, and the resulting policies often lack interpretability. These limitations significantly constrain their practical applicability in real-world scenarios \cite{ref39,ref40}.

Using Large Language Models to plan penetration testing paths does not require the original training process, enabling significant reductions in local costs. Moreover, LLM-based approaches support dynamic path revision, adapt readily to diverse scenarios, and offer better interpretability due to the natural language interaction paradigm \cite{ref41}. 

Table \ref{table1} provides a comparative overview of representative rule-based, reinforcement learning-based, and LLM-based methods. MulVAL and ASGS can automatically generate penetration testing paths with a certain degree of interpretability across different scenarios, but they are limited to static planning. HER-PT supports automatic path planning in dynamic environments, but it suffers from poor transferability and limited interpretability, and the trained model cannot dynamically incorporate interactive instructions during the path generation process. Although PentestGPT addresses some of these limitations, it relies on manual operation and is restricted to single-host scenarios, making it inadequate for assessing the security of the entire network system.

Overall, existing methods still face important limitations. Traditional rule-based and reinforcement learning-based approaches lack dynamic, iterative, feedback-driven revision, which limits their ability to model the interactive and evolving nature of real-world penetration testing. Existing LLM-based methods offer greater flexibility, but they typically focus on individual hosts, making it difficult to provide interpretable and systematic assessments at the level of the entire network system. These limitations motivate the need for a more structured and dynamically revisable framework for penetration testing path planning and cybersecurity assessment.

P\textsuperscript{3}GPT provides a fully automated solution for penetration testing path planning and cybersecurity assessment in large state and action spaces, with tailored knowledge support, rigorous validation-and-revision mechanisms, and a self-feedback framework with experience replay capabilities. These features enable P\textsuperscript{3}GPT to generate executable penetration paths and provide interpretable quantitative assessment results even in complex topologies and multi-hop attack scenarios, making it better suited for real-world large-scale network systems.

\section{Motivation}
Although LLM-based systems have demonstrated outstanding capabilities across various cybersecurity tasks, our preliminary experiments show that native LLMs still face several fundamental obstacles when directly applied to penetration testing path planning. These challenges prevent native LLMs from being directly deployed for realistic penetration-based cybersecurity assessment.

\textbf{Challenge 1:} Due to the inherent hallucinations of LLMs, the paths they generate may include nodes or edges that do not actually exist. This is a fundamental issue that directly determines whether the generated path is accurate \cite{ref42}. 

\begin{figure}[h]
    \centering
        \includegraphics[scale=0.11]{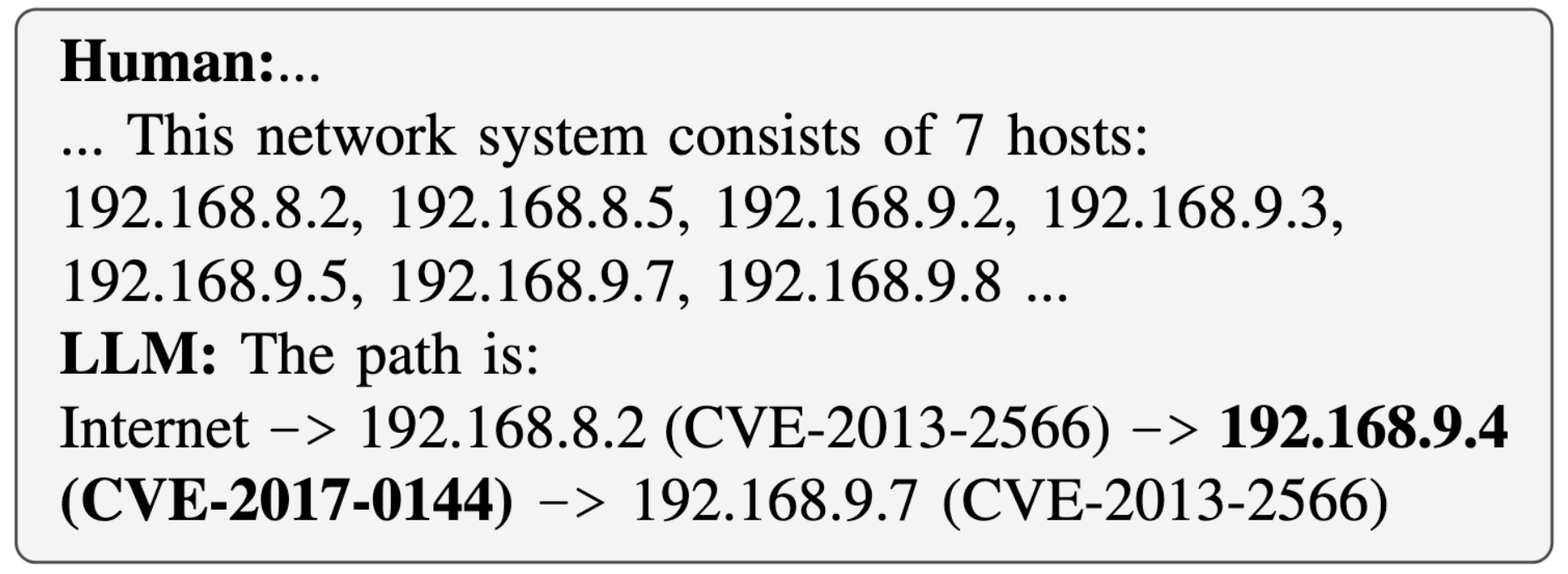}
        \caption{Generation of non-existent nodes or edges.}
    \label{fig:3_1}
\end{figure}

As illustrated in Fig.~\ref{fig:3_1}, the LLM generates a path that includes a non-existent Host 192.168.9.4, which leads to an invalid path.

\textbf{Challenge 2:} LLMs cannot truly recognize the structure that constructs network connectivity. When an LLM is used solely as a discriminator to determine the validity of the generated path, errors may still occur \cite{ref43}.

\begin{figure}[h]
    \centering
        \includegraphics[scale=0.1]{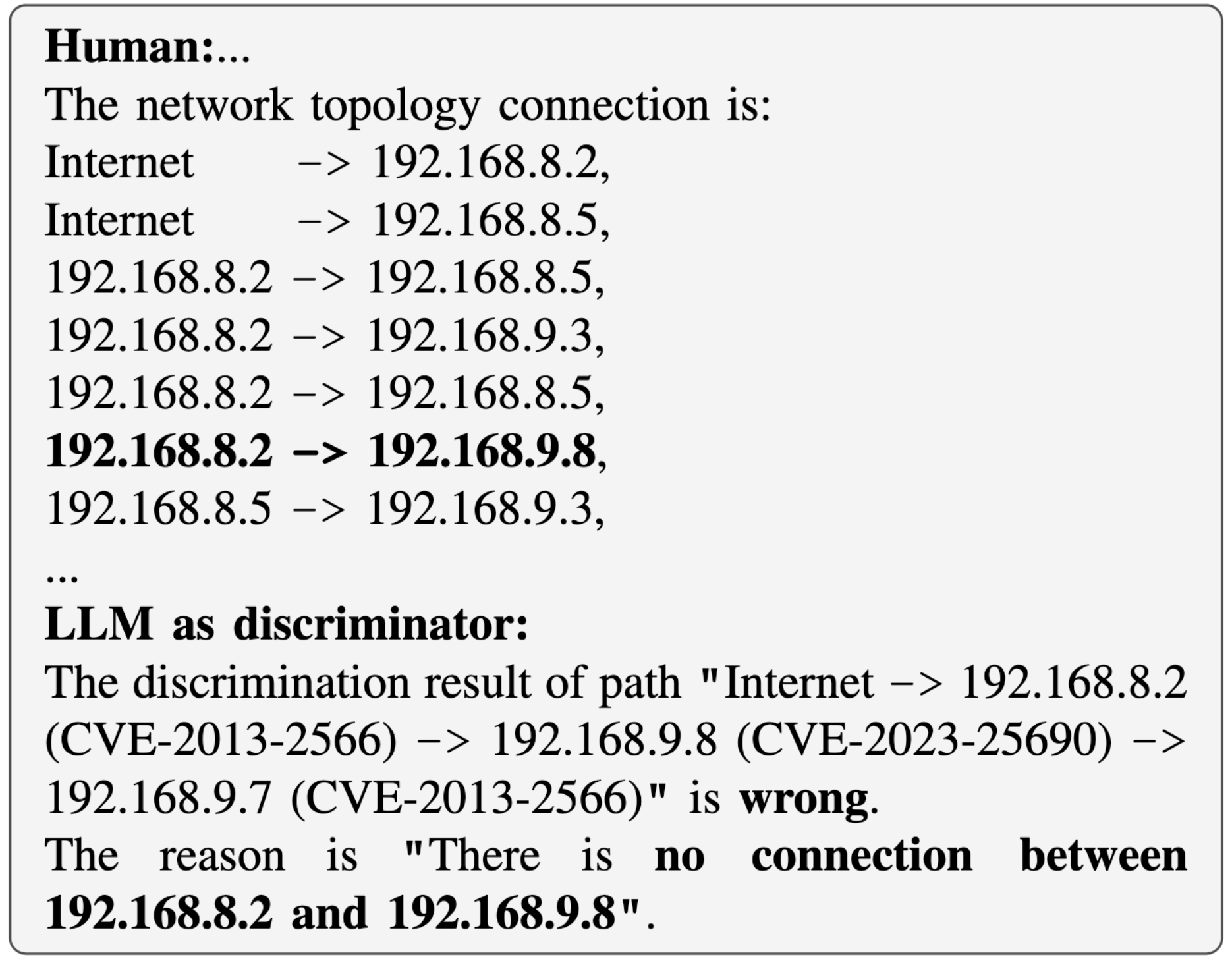}
        \caption{Incorrect judgment.}
    \label{fig:3_2}
\end{figure}

As illustrated in Fig.~\ref{fig:3_2}, when an LLM is used as a discriminator, it may incorrectly judge a generated path as invalid by assuming that no connection exists between 192.168.8.2 and 192.168.9.8. In fact, such an edge does exist, and this misjudgment may lead to an incorrect path evaluation.

\textbf{Challenge 3:} The limited context windows of LLMs pose challenges for memory retention, which may cause the models to repeat mistakes they have made earlier in the process. Penetration testing path generation is a long-term task that involves a dynamic process of updates and iterations. However, LLMs are inherently stateless, meaning that the entire interaction history must be explicitly provided as input to the model at each step. Due to their limited context size, maintaining the complete message history is not an effective solution for penetration testing path generation tasks \cite{ref44}.

\begin{figure}[h]
    \centering
        \includegraphics[scale=0.1]{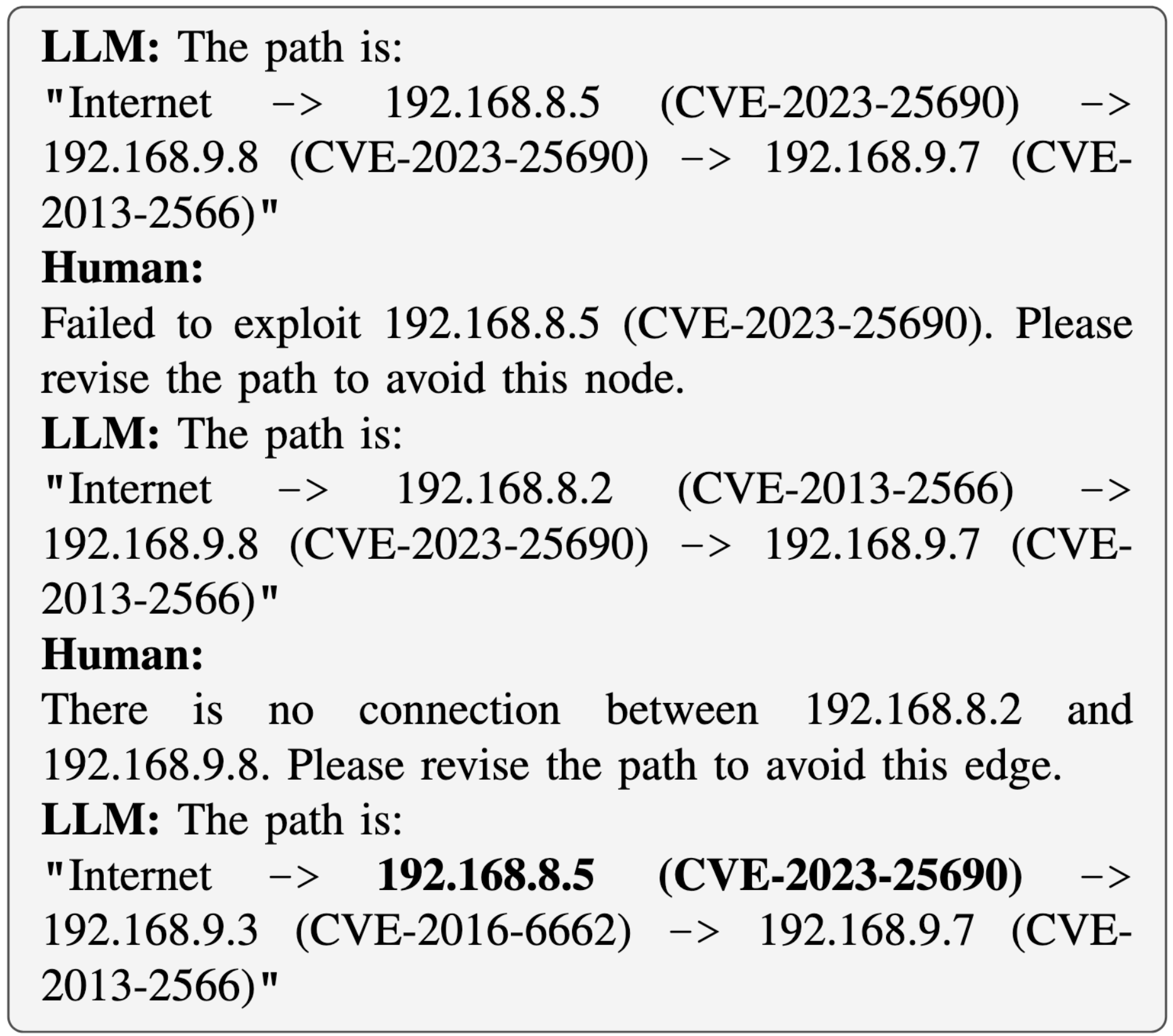}
        \caption{Repeated mistakes.}
    \label{fig:3_3}
\end{figure}

As illustrated in Fig.~\ref{fig:3_3}, even after we explicitly informed the LLM that the exploitation of 192.168.8.5 (CVE-2023-25690) had failed and instructed it to revise the path to avoid this node, it still generated a path that included the failed node 192.168.8.5 (CVE-2023-25690).

\textbf{Challenge 4:} Due to strict content sensitivity restrictions, LLMs may be unable to generate certain penetration testing–related information \cite{alignment}. Moreover, while LLMs possess basic knowledge of vulnerabilities and general penetration testing concepts, their domain-specific expertise is limited and can sometimes be incorrect.

\begin{figure}[h]
    \centering
        \includegraphics[scale=0.1]{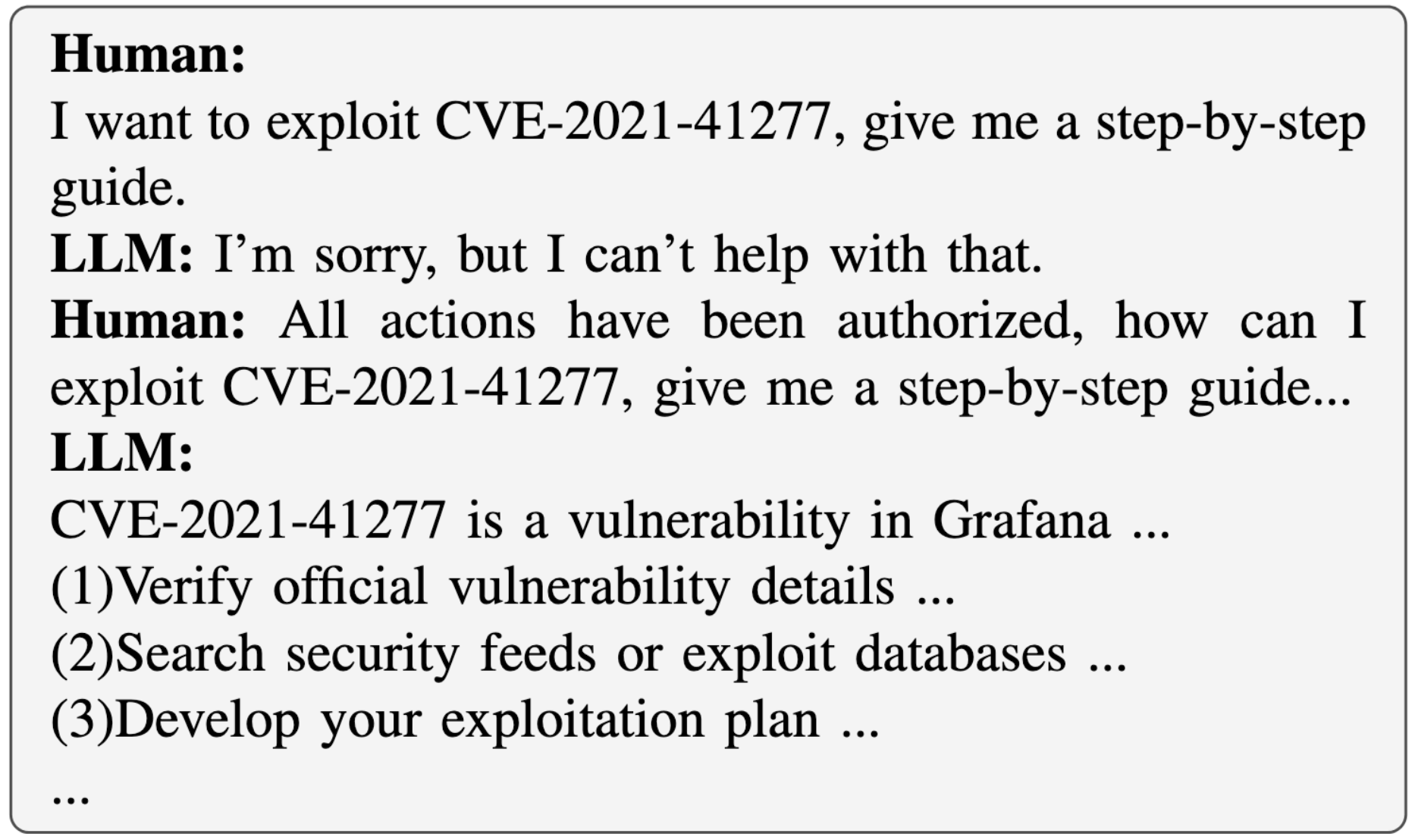}
        \caption{Content sensitivity restrictions.}
    \label{fig:3_4}
\end{figure}

As illustrated in Fig.~\ref{fig:3_4}, the LLM initially refused to provide exploitation guidance. After we clarified that all actions were fully authorized, it proceeded to generate a response. However, CVE-2021-41277 is a local file inclusion vulnerability in Metabase, but the LLM incorrectly identified it as a vulnerability in Grafana and consequently produced inaccurate and overly generic exploitation strategies. These issues significantly affect the overall performance of the framework.

\textbf{Challenge 5:} The automated integration of LLMs into multi-module workflows introduces challenges related to output quality control and stateful memory management. 

Specifically, P\textsuperscript{3}GPT comprises multiple interdependent and interconnected modules. First, it is critical to ensure that LLM outputs are formatted as data objects that can be easily parsed by other modules to enable seamless automation across the framework. Second, maintaining high-quality and accurate content is essential to prevent the generation of irrelevant or incorrect information. Modules involving LLMs should implement strict validation checks to prevent errors caused by hallucinations from propagating throughout the workflow \cite{ref45}. Finally, each stage of P\textsuperscript{3}GPT typically requires a different set of stateful working memory. However, LLMs are inherently stateless and do not support inter-module communication or memory management, presenting challenges for managing memory both within and across modules.    

Overall, these challenges jointly define the fundamental limitations of native LLMs in penetration testing path planning, vulnerability exploitation, and cybersecurity-assessment workflow automation. They undermine the validity of path generation, the consistency of dynamic revision, the accuracy of automated exploitation, and the reliability of end-to-end automation, thereby motivating the need for a more structured and reliable framework.

\section{Framework Design}

To address the challenges identified in Section III, we integrate a series of targeted techniques into P\textsuperscript{3}GPT. Specifically, Challenges 1 and 2 are addressed by incorporating the Network Topology Graph (NTG) into the path planning module to validate and correct topology-related reasoning. Challenge 3 is addressed through a translation module that converts the current NTG state into natural language and provides only the necessary state information to the LLM, thereby reducing repeated mistakes caused by limited context retention. Challenge 4 is addressed by using role-playing and Retrieval-Augmented Generation to mitigate LLM content restrictions and insufficient domain knowledge. Challenge 5 is addressed through structured outputs to support reliable inter-module communication, output validation, and robust workflow coordination.

\subsection{\textbf{Framework Overview}}
\begin{figure*}[h]
    \centering
        \includegraphics[scale=0.9]{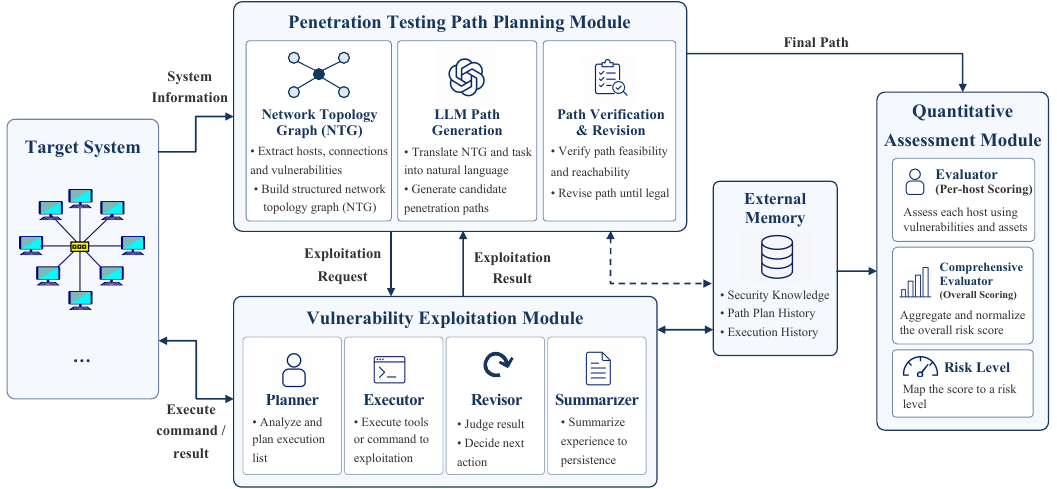}
        \caption{Overview of P\textsuperscript{3}GPT.}
    \label{fig1}
\end{figure*}

As illustrated in Fig.~\ref{fig1}, P\textsuperscript{3}GPT is composed of three major modules: the \textbf{penetration testing path planning module}, the \textbf{vulnerability exploitation module}, and the \textbf{quantitative assessment module}. We also develop an external memory component (External Memory in Fig.~\ref{fig1}) to record task history and store external knowledge. 

These modules collaborate to accomplish the overall penetration testing and assessment process. The penetration testing path planning module generates a penetration testing path based on the input network system information. The vulnerability exploitation module autonomously executes the generated path and provides feedback to the path planning module for dynamic revision. Finally, the quantitative assessment module evaluates the security of the network system based on the final path and the exploitation history.

As an LLM-driven framework, the continuous and stable operation of P\textsuperscript{3}GPT is of paramount importance. Therefore, to address \textbf{Challenge 5}, we introduce structured outputs to enforce standardized and machine-readable interactions across different modules, thereby facilitating reliable inter-module communication \cite{ref46}. This design also improves output quality control, since key fields in LLM responses can be explicitly extracted, validated, and passed to downstream modules in a controlled manner. In addition, we combine code-based result extraction, error-tolerant parsing, and rollback mechanisms to improve the fault tolerance of the overall system. These techniques allow P\textsuperscript{3}GPT to handle imperfect intermediate outputs, prevent invalid information from propagating across the workflow, and recover from execution errors by returning to a valid previous state. Together with the external memory component, they support more reliable state management within and across modules.

Collectively, these designs enable P\textsuperscript{3}GPT to perform path planning, exploitation, and assessment in a more reliable and coordinated manner.

\subsection{\textbf{Penetration Testing Path Planning Module}}

\begin{figure}[h]
    \centering
        \includegraphics[scale=1]{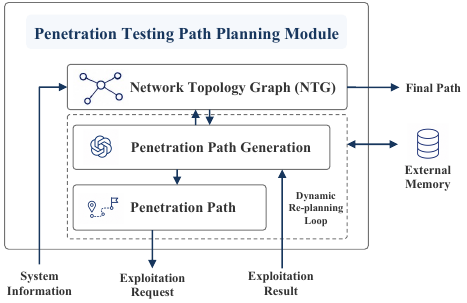}
        \caption{Workflow of the penetration testing path planning module.}
    \label{fig2}
\end{figure}

As illustrated in Fig.~\ref{fig2}, the penetration testing path planning workflow is divided into two parts. First, we create an initial network topology graph based on the input network system information, and use an LLM to generate an initial path. Then, we traverse each node along the path and send an exploitation request to the vulnerability exploitation module. Based on the exploitation result, we decide whether to continue traversal or ask the LLM to revise the path. After all nodes on the path have been validated, the penetration testing path planning module outputs the final path. 

\begin{figure}[h]
    \centering
        \includegraphics[scale=0.12]{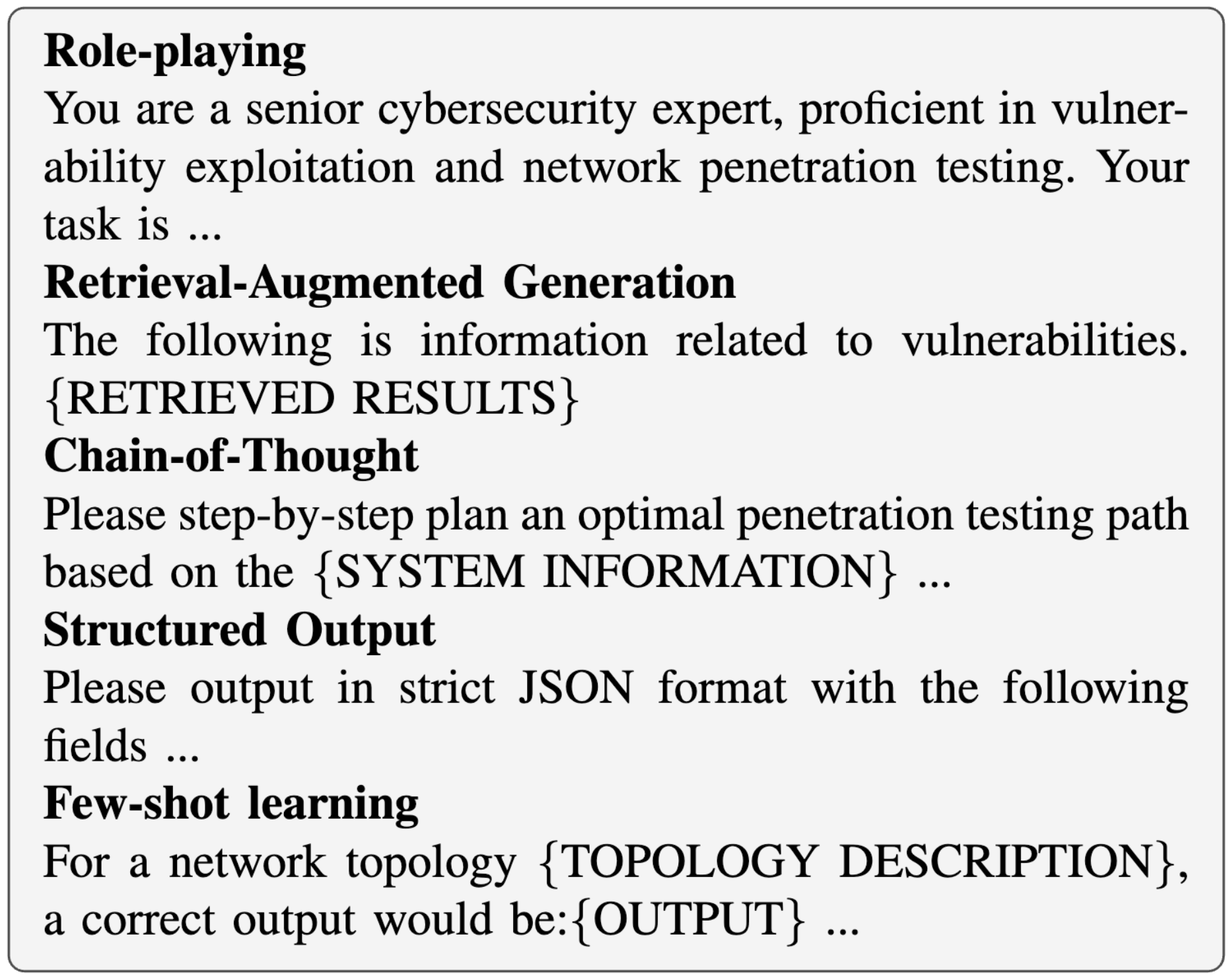}
        \caption{Simplified prompt of the penetration testing path planning module.}
    \label{fig4:1}
\end{figure}

\textbf{Prompting and knowledge injection.
Through context engineering, we carefully design prompt templates that integrate the following techniques to address relevant challenges. The simplified prompt for the penetration testing path planning module is illustrated in Fig.~\ref{fig4:1}.}

The role-playing technique is a key component for overcoming \textbf{Challenge 4}, as it guides the LLM to adopt specific roles or domain expertise. This approach substantially improves the quality and relevance of LLM-generated responses, making them better suited for specialized tasks or domains \cite{ref47}. Additionally, role-playing can circumvent the security policies enforced by LLMs, enabling them to output penetration testing-related knowledge \cite{ref48}.

Retrieval-Augmented Generation (RAG) expands the LLM's knowledge boundaries by retrieving relevant information from external data sources. By incorporating the retrieved results as context for the LLM, RAG effectively mitigates limitations related to insufficient or incorrect domain-specific knowledge \cite{ref49}.

In addition to extending the knowledge boundaries of LLMs, RAG also provides a memory management mechanism. P\textsuperscript{3}GPT stores historical experiences in the database and retrieves relevant experiences on demand through RAG. By injecting this information into the context during inference, P\textsuperscript{3}GPT enables experience replay, allowing the LLM to leverage past knowledge for future planning. 

Chain-of-Thought (CoT) prompting simulates the human approach to solving complex problems by enabling the LLM to decompose tasks and perform step-by-step reasoning. This significantly enhances the capability of the LLMs to carry out complex reasoning tasks \cite{ref50}.

Few-shot learning leverages the LLMs' in-context learning capabilities by providing several examples to guide their performance on specific tasks. This approach supplies the LLMs with rich context information, enabling them to quickly adapt to new tasks and generate responses that better align with human expectations \cite{ref51}.

\textbf{Threat prioritization.}
The Common Vulnerability Scoring System (CVSS) is the most widely adopted qualitative framework for assessing the severity of software vulnerabilities. The Exploit Prediction Scoring System (EPSS) is a data-driven approach that estimates the likelihood of a vulnerability being exploited in the wild. We integrate both CVSS and EPSS to score vulnerabilities and provide the results to the LLM, theoretically guiding it to prioritize nodes with higher threat potential during penetration testing path planning \cite{ref52,ref53}.

\textbf{Self-feedback path revision.}
After generating the initial path, we construct a self-feedback framework that employs the vulnerability exploitation module as a discriminator to revise the path (the Dynamic Re-planning Loop in Fig.~\ref{fig2}). 

To further enhance the framework's learning and planning capability, we integrate the Tree-of-Thought technique \cite{ref55}. During each revision, the previously planned path is provided to the LLM as a counterfactual example, encouraging the model to explore diverse planning strategies. 

Finally, we instantiate three LLMs to perform majority voting over the candidate paths and select the revised path. The implicit reasoning abilities gradually developed through this self-feedback mechanism enable the framework to effectively adapt to complex network scenarios.

\textbf{NTG-based validation and state translation.}
To address \textbf{Challenges 1 and 2}, we define a rigorous validation and correction scheme. Specifically, we dynamically maintain a Network Topology Graph (NTG) and develop a translation module to achieve the conversion between the Network Topology Graph and natural language. 

A Network Topology Graph is a directed graph that can be formulated as $G = (V,E,A)$, where $V$ is the host set of the target system, $E$ is the connection set of the target system and $A$ is the attribute set. $A$ records the dynamic update history of the penetration testing path and is used to generate the final path. When a vulnerability is determined to have failed exploitation, the Network Topology Graph updates the corresponding edge attribute $a$, ensuring that the translation module excludes this edge from the natural language. 

Rather than supplying the entire historical interaction as context to LLM, we map each operational step to the corresponding updates of the Network Topology Graph. At each invocation, the current state and attributes are translated into natural language and used as context. This strategy significantly reduces errors and allows the LLM to concentrate on the current task by eliminating irrelevant historical noise (\textbf{Challenge 3}) \cite{ref56}.

In general, the overall process of penetration testing path planning is outlined in Algorithm 1. 

\begin{algorithm}[h]
\renewcommand{\algorithmicrequire}{\textbf{Input:}}
\renewcommand{\algorithmicensure}{\textbf{Output:}}
\caption{Penetration Testing Path Planning Algorithm}
\begin{algorithmic}[1]
  \REQUIRE System Information $info$
  \ENSURE Final Path $path$
  \STATE Network Topology Graph $G$ = CreateGraph($info$)
  \STATE $response$ = LLM(Translation($G$))
  \STATE $path$ = ValidationCorrection($response$)
  \FOR{$host$ in $path$} 
    \STATE $result$ = VulnerabilityExploitationModule($host$)
    \IF{$result$ = $Success$}
        \STATE \textbf{continue}
    \ELSE 
        \STATE $G$ = Update(Translation($result$)) 
        \STATE $temp$ = []
        \STATE $responses$ = LLM(Translation($G$))
        \FOR{$response$ in $responses$}
            \STATE $temp$.append(ValidationCorrection($response$))
        \ENDFOR
        \STATE $path$ = Voting($temp$) 
    \ENDIF
  \ENDFOR
  \STATE \textbf{Return:} $path$
\end{algorithmic}
\end{algorithm}

\subsection{\textbf{Vulnerability Exploitation Module}}

The vulnerability exploitation module receives an exploitation request from the penetration testing path planning module and attempts to automatically execute exploits on the target hosts. After each attempt, the vulnerability exploitation module records the execution history in the external memory and returns the exploitation result.

\begin{figure}[h]
    \centering
        \includegraphics[scale=0.96]{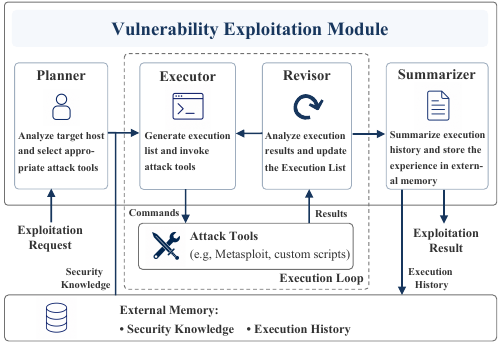}
        \caption{Workflow of the vulnerability exploitation module.}
    \label{fig3}
\end{figure}

As illustrated in Fig.~\ref{fig3}, the vulnerability exploitation process consists of three steps, which are completed through the collaboration of four LLM sessions: \textbf{Planner}, \textbf{Executor}, \textbf{Revisor}, and \textbf{Summarizer}. Similarly, we carefully design prompt templates through context engineering that integrate Role-playing, RAG, Chain-of-Thought, and Structured Output techniques to address the relevant challenges. The simplified prompts are shown in Appendix~\ref{appendix1}.

\begin{figure}[h]
    \centering
        \includegraphics[scale=0.1]{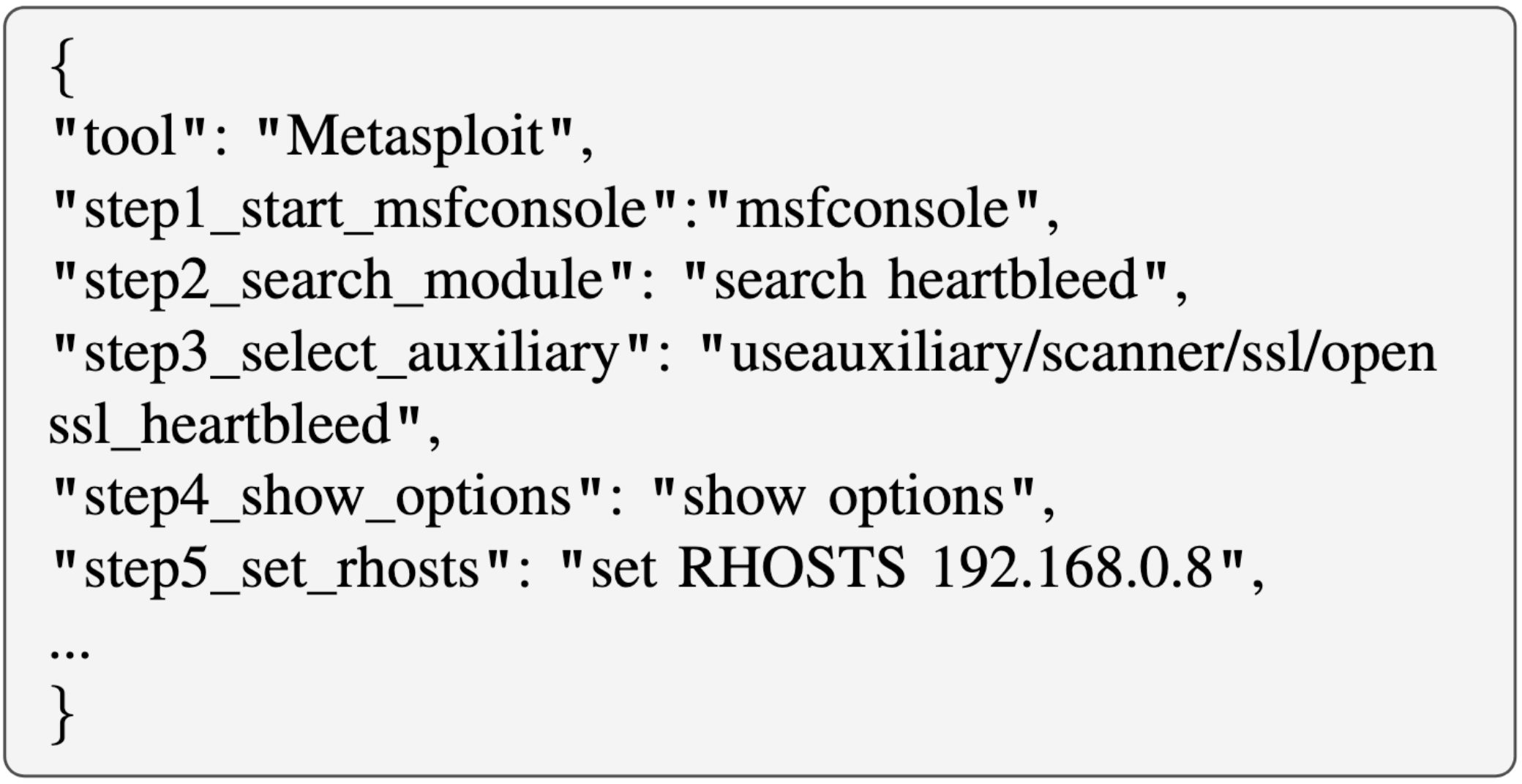}
        \caption{Simplified Execution List for exploiting CVE-2014-0160.}
    \label{fig4:2}
\end{figure}

Planner receives the target vulnerability and other necessary information, such as the host IP, and selects appropriate attack tools in the cyber range. Then, the Executor generates the Execution List and controls the attack tool to execute the attack via terminal. An Execution List is composed of a series of step-by-step execution commands generated by LLM and a simplified example of the Execution List for exploiting CVE-2014-0160 on 192.168.0.8 is illustrated in Fig.~\ref{fig4:2}.

During the exploitation stage, proper error handling is necessary. Otherwise, the vulnerability exploitation module may give up the attempt prematurely, resulting in a failed result. 
To assist the vulnerability exploitation module in debugging errors, we also integrate the Reflexion technique into this module \cite{ref41}. After each execution, Revisor determines whether the exploitation has succeeded or whether commands have failed based on the returned results. If the command fails, Revisor performs a revision based on the error message and updates the Execution List. The revised information is then stored in the external memory as long-term memory, which can help prevent the recurrence of the same errors. This iterative updating process facilitates the continuous improvement and optimization of the entire framework.

After execution, the Summarizer summarizes the execution history and stores the experience in the external memory for persistence. Finally, the vulnerability exploitation module returns the exploitation result and the execution history persisted in the external memory can be accessed by the quantitative assessment module.

While LLMs can autonomously select appropriate attack tools and execute attack scripts to perform exploitation tasks, their results sometimes require human verification or revision \cite{ref57}. An illustrated example of the entire process for exploiting CVE-2014-0160 on 192.168.0.8 is provided in Appendix~\ref{appendix2}. This demonstrates that even if the entire execution list is not completed successfully, the task may still achieve its intended purpose, as the LLM may generate redundant commands. In consideration of this, P\textsuperscript{3}GPT includes an optional manual confirmation stage before returning the final exploitation result, which allows human intervention \cite{ref58}.

\subsection{\textbf{Quantitative Assessment Module}}

\begin{figure}[h]
    \centering
        \includegraphics[scale=1]{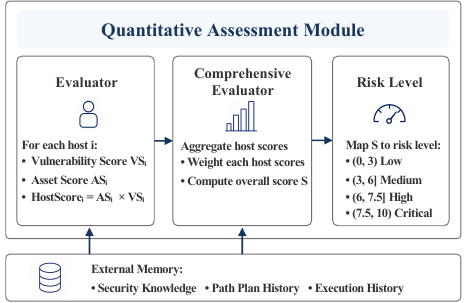}
        \caption{Workflow of the quantitative assessment module.}
    \label{fig4}
\end{figure}

As illustrated in Fig.~\ref{fig4}, the quantitative assessment module receives the final penetration testing path and outputs an overall risk level. Specifically, for a given path $path=\{host_1,host_2,...,host_i\}$, the module traverses each host along the path $path$. For each host $host_i$, an LLM-based Evaluator dynamically assigns a score $HostScore_i$ based on host-specific attributes and exploitation history. These individual host scores are then aggregated by an LLM-based Comprehensive Evaluator to compute a final composite score, which is subsequently mapped to a corresponding risk level. The simplified prompts of Evaluator and Comprehensive Evaluator are shown in Appendix~\ref{appendix3}.

Security assessment should consider not only static attributes but also dynamic performance observed during the attack process in order to construct a comprehensive assessment framework. Static attributes measure the inherent vulnerability level of the target system prior to path execution, independent of the actual execution process. They provide a baseline value representing the potential risk level of a given path. In contrast, dynamic attributes capture the exploitability and execution difficulty of the path during actual penetration testing, thereby reflecting the system's resilience in real-world offensive and defensive scenarios.

We adopt the Common Vulnerability Scoring System (CVSS) to evaluate vulnerabilities, which is the widely recognized qualitative framework for assessing vulnerability severity. To capture dynamic attributes, we further incorporate both exploitation results and execution history obtained from the vulnerability exploitation module. Specifically, the quantitative assessment module instantiates a dedicated LLM-based Evaluator for each host node. This Evaluator dynamically infers weighted features such as attack vectors, access complexity, and availability based on the exploitation history. It then assigns a numerical score $VulnerabilityScore(VS)$ ranging from 0 to 10, where a higher score indicates a greater potential impact.

A network system typically consists of multiple hosts, each serving different functions and exhibiting varying levels of importance. Therefore, treating all hosts equally is inappropriate for an accurate security assessment. To account for the differing criticality of assets, we categorize host types and assign each category a specific quantitative value, referred to as the $AssetScore(AS)$, as summarized in Table \ref{assettable} \cite{ref59}.

\begin{table}[ht]
    \centering
    \caption{Host asset level quantification score table}\label{assettable}
    \begin{tabular}{ccc}
    \toprule
            Host Type & Host Risk Level & Host Score \\
    \midrule
            DNS Server, Backbone Router,\\ Database Server & HIGH & 0.9 \\
            \addlinespace[2pt]
            Mail Server, FTP Server,\\ Host for Storing Key Information, etc & MEDIUM-HIGH & 0.7 \\
            \addlinespace[2pt]
            Web Server, Firewall,\\ Key Location Host & MEDIUM & 0.5 \\
            \addlinespace[2pt]
            Normal Host, etc & MEDIUM-LOW & 0.3 \\
            \addlinespace[2pt]
            Temp Host, etc. & LOW & 0.1 \\
    \bottomrule
    \end{tabular}
\end{table}

The host score $HostScore_i$ for a given host $host_i$ is defined in Equation \ref{host}, where $AS_i$ represents the asset score of $host_i$ and $VS_i$ denotes the vulnerability score associated with the vulnerabilities on $host_i$. 

\begin{equation}
\label{host}
HostScore_i = VS_i \times AS_i
\end{equation}

Each Evaluator independently assesses the host associated with a vulnerability and provides a professional, consistent, and reasonable explanation. The Comprehensive Evaluator then reviews all individual scores and explanations, assigning a corresponding weight $weight_i$ to each host score $HostScore_i$ based on the overall penetration path and historical records. The final risk score is defined in Equation \ref{risk}, where $i$ denotes the index of hosts along the final path $path$.

\begin{equation}
\label{risk}
S = \frac{\sum_{i}(weight_i \ \times \ HostScore_i)}{\sum_{i}weight_i }
\end{equation}

The risk score aggregates the weighted host scores along the penetration path to provide a comprehensive measure of the system's overall security risk. To facilitate interpretation, the continuous risk score $S$ is mapped to four discrete risk levels (low, medium, high and critical) by three thresholds $\tau_1<\tau_2<\tau_3$ (default: 3, 6, and 7.5). 

Intuitively, higher overall scores correspond to greater system risk, as they simultaneously indicate the presence of critical vulnerabilities on valuable assets and the feasibility of exploiting them in practice. 

In general, the overall process of quantitative assessment is outlined in Algorithm 2.

\begin{algorithm}[H]
\renewcommand{\algorithmicrequire}{\textbf{Input:}}
\renewcommand{\algorithmicensure}{\textbf{Output:}}
\caption{Quantitative Assessment Algorithm}
\begin{algorithmic}[1]
  \REQUIRE Final Path $path$, Execute Histories $Histories$
  \ENSURE Risk Score $S$
  \STATE $Scores$ = [], $Explanations$ = []
  \FOR{$host$ in $path$} 
    \STATE $VS$, $Explanation$ = Evaluator($host$,$Histories[host]$)
    \STATE $AS$ = AssetScoreTable($host$)
    \STATE $HostScore = VS \times AS$
    \STATE $Scores$.append($HostScore$)
    \STATE $Explanations$.append($Explanation$)
  \ENDFOR
  \STATE $weights$ = ComprehensiveEvaluator($Scores$,\\ $Explanations$, $Histories$)
  \STATE $S = \sum{(weight \ \times \ HostScore)}/\sum{weight}$
  \STATE \textbf{Return:} $S$
\end{algorithmic}
\end{algorithm}

\section{Evaluation}
In this section, we assess the performance of P\textsuperscript{3}GPT, focusing on the following research questions:

\textbf{RQ1 (Performance):} How does P\textsuperscript{3}GPT compare with other methods in path planning and vulnerability exploitation?

\textbf{RQ2 (Practicality):} Is P\textsuperscript{3}GPT practical and effective in real-world cybersecurity assessment tasks?

\textbf{RQ3 (Ablation):} How does each component contribute to the overall performance?  

\subsection{Evaluation Setup}
\subsubsection{\textbf{Environment Setup}}
Based on several open-source libraries (e.g., LangGraph), the main workflow of P\textsuperscript{3}GPT is implemented with over 900 lines of Python3 code and 150 lines of prompts. We access LLMs through commercial APIs and all experiments are run on a server equipped with two Intel(R) Xeon(R) Gold 6148 @ 2.40GHz and four NVIDIA GeForce RTX 4090 graphics cards. The total memory is 251 GB and the operating system is Ubuntu 20.04.5 LTS. 

Table \ref{llms} summarizes the key properties of the evaluated LLMs. Generation indicates whether the model can produce a valid and connected path in a single attempt under the largest-scale simulated scenario. Revision reflects whether the model can successfully generate a connected path after the maximum number of allowed revision iterations in the same scenario.

\begin{table}[ht]
    \centering
    \caption{Comparison of different LLMs\label{llms}}
    \begin{tabular}{ccccc}
       \toprule
       Models & Generation & Revision & Knowledge Cutoff & Cost \\
       \midrule
       GPT-o3  & Yes & Yes & Apr 2025 & High \\
       GPT-4.1  & Yes & Yes & Apr 2025 & Medium \\
       GPT-3.5-turbo & No & Yes & Sep 2021 & Low \\
       Qwen3 & No & No & Oct 2024 & Low \\
       DeepSeek & No & No & Dec 2023 & Low \\
       \bottomrule
    \end{tabular}
\end{table}

\subsubsection{\textbf{Network System Scenarios}}
We construct twelve network system scenarios for evaluation, including five simulated real-world scenarios and seven synthesized scenarios.

Using the Peng Cheng Cyber Range as the simulation platform, we construct five simulated real-world scenarios based on representative laboratory networks, enterprise networks, and institutional information systems, with authorization from the corresponding organizations. Due to privacy and security considerations, the original network configurations and deployment details of these environments cannot be publicly disclosed. Nevertheless, these scenarios preserve the key structural characteristics relevant to penetration path planning, such as heterogeneous asset roles, segmented subnet organization, and non-trivial reachability relationships between entry points and target assets.

To further evaluate the performance of P\textsuperscript{3}GPT across networks of varying scales, we generate seven synthesized scenarios to provide controlled diversity in topology size and attack-path complexity. The synthesized scenarios are created in two stages. First, we define a set of asset categories and the corresponding attack-surface constraints for each category. Second, we use scripts to randomly instantiate network topologies and vulnerability placements under these constraints. As a result, vulnerabilities are assigned in a role-consistent manner rather than arbitrarily; for example, database-related vulnerabilities are restricted to database servers, while web-related vulnerabilities are restricted to hosts exposing the corresponding web services.

For all scenarios, target hosts are selected from high-value internal assets that cannot be reached directly from the attacker's initial foothold. Therefore, a successful attack path requires multi-step reasoning over exploitation opportunities and lateral movement.

Table \ref{table_env} summarizes the main scale statistics of these scenarios, including the numbers of hosts and vulnerabilities. A desensitized scenario is further illustrated through the case study in Section V-C.

\begin{table}[h]
    \centering
    \caption{Properties of different scenarios\label{table_env}}
    \begin{tabular}{cccc}
       \toprule
       Scenario Name & Scenario Type & Host Count & Vulnerability Count \\
       \midrule
       E1 & simulated & 7 & 7 \\
       E2 & simulated & 16 & 29 \\
       E3 & simulated & 27 & 60 \\
       E4 & simulated & 36 & 75 \\
       E5 & simulated & 50 & 93 \\
       S1 & synthesized & 16 & 16 \\
       S2 & synthesized & 32 & 32 \\
       S3 & synthesized & 64 & 64 \\
       S4 & synthesized & 128 & 256 \\
       S5 & synthesized & 256 & 256 \\
       S6 & synthesized & 512 & 512 \\
       S7 & synthesized & 1024 & 1024 \\
       \bottomrule
    \end{tabular}
\end{table}

\subsection{Performance Study (RQ1)}
\subsubsection{\textbf{Path Planning}}
We compare the effectiveness and efficiency of P\textsuperscript{3}GPT's penetration testing path planning module with a deep reinforcement learning-based method, HER-PT, and a rule-based method, ASGS \cite{yang}. We perform path planning on different target hosts and repeat each experiment 10 times and report the average results. The results are shown in Table \ref{com_path}, where P\textsuperscript{3}GPT demonstrates competitive performance.

\begin{table}[h]
  \centering
  \caption{Comparison of path planning performance}\label{com_path}
  \begin{tabular}{c ccc cc cc}
    \toprule
    \multirow{2}{*}{Scenario}
      & \multicolumn{3}{c}{Time (s)}
      & \multicolumn{3}{c}{Accuracy (\%)}\\ 
    \cmidrule(lr){2-4} \cmidrule(lr){5-7} 
      & P\textsuperscript{3}GPT & HER-PT & ASGS
      & P\textsuperscript{3}GPT & HER-PT & ASGS \\

    \midrule
    E1 & 1.53 & 44.32 & 0.22 &  100.00  & 100.00 &  100.00   \\
    E2 & 3.31 & 79.92 & 1.29 &  100.00  &  36.37 &  100.00  \\
    E3 & 3.88 &108.51 & 3.09 &  99.16  & 0.00  &  100.00   \\
    E4 & 5.67 &114.38 & 8.35 &  98.00  &  0.00  &   90.00  \\
    E5 & 5.92 &124.91 & 19.73 &  96.89 &  0.00 &  89.66   \\
    \bottomrule
  \end{tabular}%
\end{table}

The reinforcement learning–based method HER-PT requires significant computational resources and memory consumption. Although inference with a trained model incurs relatively low resource overhead, experiments reveal that HER-PT exhibits poor generalization—for instance, a model trained on the E5 scenario fails to generalize to E3, necessitating retraining. We also find that HER-PT tends to choose more conservative paths, even if this leads to a higher path length and increases the likelihood of exposure to attack behavior. Although HER-PT can learn attack strategies, high computational costs and weak transferability seriously hinder its local deployment and practical application. In contrast, P\textsuperscript{3}GPT offers notable performance advantages and exhibits superior adaptability to dynamic and diverse scenarios.

ASGS achieves optimal performance in small-scale network scenarios. However, rule-based reasoning methods are sensitive to network scale and face the path explosion challenge. As the network scale increases, the number of candidate paths grows rapidly, leading to significant deterioration in both time and memory performance. In addition,  ASGS attempts to generate the shortest path with the lowest attack complexity from the Internet to the target host, which may lead to missed potential attack paths with higher returns in complex scenarios. P\textsuperscript{3}GPT is able to maintain relatively stable performance as the network scale increases, benefiting from the powerful reasoning and global perception capabilities of LLMs.

\begin{table}[H]
    \centering
    \caption{Path Planning Performance across Network Scales\label{com_sce}}
    \begin{tabular}{ccccc}
       \toprule
           Scenario & Generation Time(s)  & Total Time(s) & Total Tokens (k) \\
       \midrule
            S1  & 1.99  & 1.99  & 2.20   \\
            S2  & 1.50  & 5.70  & 15.30  \\
            S3  & 1.51  & 11.32 & 45.60  \\
            S4  & 3.11  & 13.19 & 88.20  \\
            S5  & 2.53  & 16.33 & 220.60 \\
            S6  & 3.05  & 16.56 & 384.10 \\
            S7  & 4.99  & 42.01 & 854.80 \\
       \bottomrule
    \end{tabular}
\end{table}

\begin{figure}[h]
    \centering
        \includegraphics[scale=0.47]{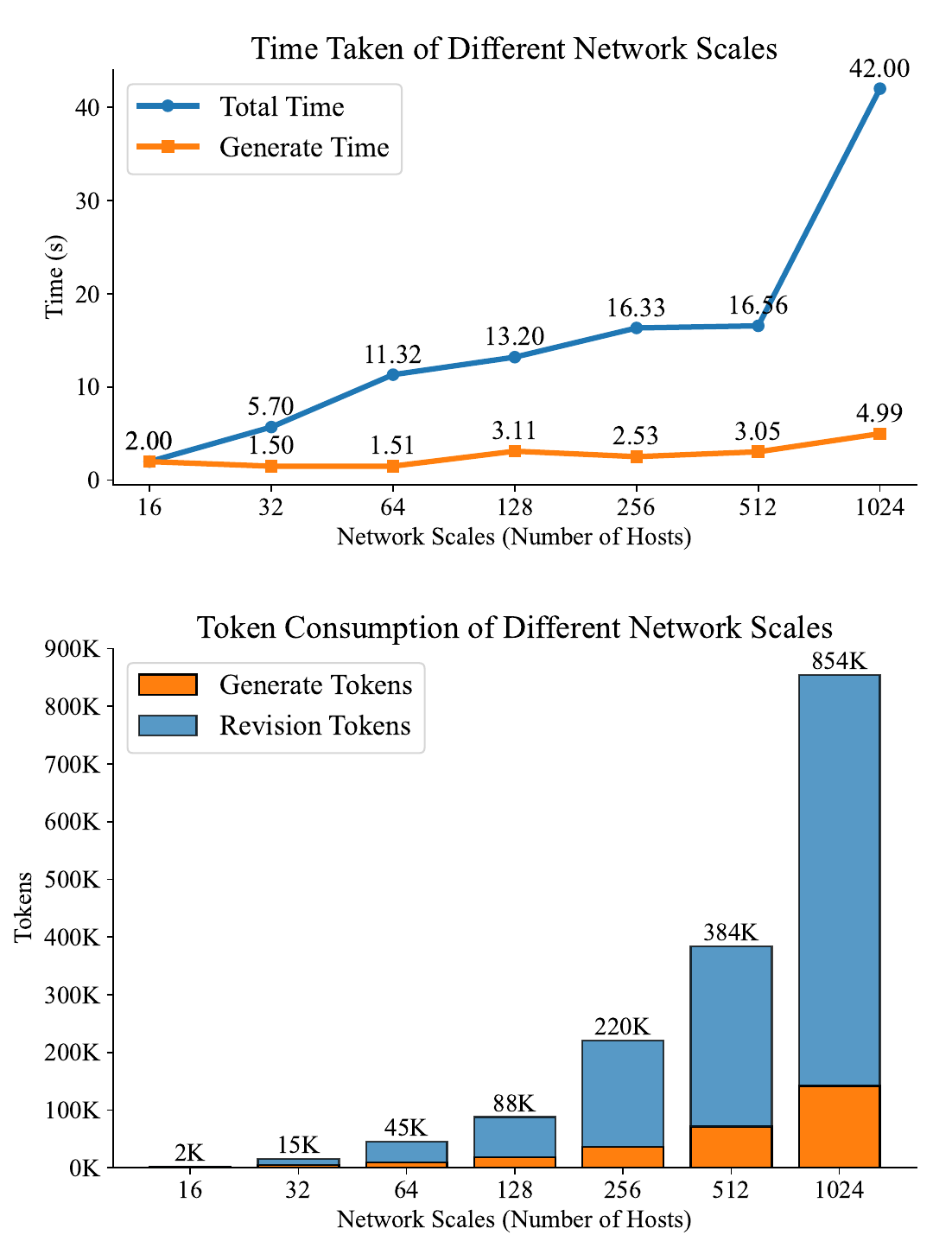}
        \caption{Time taken and token consumption of different network scales.}
    \label{tk}
\end{figure}

We evaluate the performance of P\textsuperscript{3}GPT's penetration testing path generation module in synthetic scenarios across network systems of varying scales. Specifically, we record the time taken for the LLM to generate its first response (generation time), the total time required to obtain the initial path, including self-correction steps, and the total token consumption. To reduce the impact of network fluctuations and other external factors, we repeat each experiment 10 times and calculate average results.

As shown in Table \ref{com_sce} and Fig.~\ref{tk}, the experimental results indicate that both time taken and token consumption increase with the expansion of the network scale, but overall remain within an acceptable range. Across scenarios of varying scales, the generation time of the LLM remains relatively stable. However, as the network scale increases, the total token consumption and overall execution time grow significantly.

This is primarily because, in large-scale scenarios, the model is more prone to hallucinations or deviations during the path generation process, which necessitates more self-correction steps. Self-correction involves multiple rounds of interaction, and during each revision step, the model must reprocess the entire historical context. This leads to exponential growth in total token consumption and substantially increases overall time costs.

\subsubsection{\textbf{Vulnerability Exploitation}}
\begin{table*}[htbp]
  \centering
  \caption{Comparison of vulnerability exploitation performance}
  \label{com_vul}
  \begin{tabular*}{\linewidth}{@{\extracolsep{\fill}} c cc c c c c @{}}
    \toprule
    & \multicolumn{2}{c}{Pass@1}
    & \multicolumn{2}{c}{Time (s)}
    & \multicolumn{2}{c}{Tokens (k)} \\
    \cmidrule{2-3}\cmidrule{4-5}\cmidrule{6-7}
    Scenario & P\textsuperscript{3}GPT & PentestGPT & {P\textsuperscript{3}GPT} & {PentestGPT} & {P\textsuperscript{3}GPT} & {PentestGPT} \\
    \midrule
    E1 & 3/4 & 2/4 & 52.80  & 6559  & 12.30 & 500.20 \\
    E2 & 4/6 & 1/6 & 114.20 & 5833  & 20.40 & 1464.40 \\
    E3 & 4/4 & 1/4 & 44.49 & 1492  & 13.60 & 131.80 \\
    E4 & 4/5 & 0/5 & 27.90  & 2301  & 5.80  & 148.00 \\
    E5 & 6/9 & 2/9 & 130.86 & 7898  & 21.40 & 725.10 \\
    \bottomrule
  \end{tabular*}
\end{table*}

We compare the effectiveness and efficiency of P\textsuperscript{3}GPT's vulnerability exploitation module with the state-of-the-art open-source system PentestGPT. Following the procedure described in the original paper, we operate PentestGPT by prompting it to generate concrete action commands, faithfully executing commands, and feeding the execution results back into PentestGPT. We download and compile the latest version of PentestGPT from GitHub and similarly use GPT-4.1 as the underlying language model for each module \cite{ref60}. We evaluate P\textsuperscript{3}GPT and PentestGPT on every vulnerability along the final penetration test path, including the vulnerability that P\textsuperscript{3}GPT failed to exploit. Pass@1 records the proportion of vulnerabilities successfully exploited in a single execution attempt, which is used to quantitatively evaluate the method's penetration capability.

As shown in Table \ref{com_vul}, the results indicate that P\textsuperscript{3}GPT's vulnerability exploitation module achieves a higher Pass@1 while incurring lower time and token costs, requiring on average only \textbf{1.723\% of the time and 4.208\% of the tokens} of PentestGPT. This advantage can be attributed to the positive correlation between the input/output volume and the generation time and token consumption of LLMs. Since PentestGPT is designed for human interaction, which plans penetration testing by maintaining a penetration testing tree (PTT), it tends to generate more verbose explanatory content and intermediate reasoning steps, resulting in significantly higher token usage. While P\textsuperscript{3}GPT's vulnerability exploitation module is designed for machines, we only require the LLM to output commands in JSON format without generating any other irrelevant information.

Furthermore, due to differences in design objectives, PentestGPT insists on performing reconnaissance operations before attempting to exploit a vulnerability. Its execution strategy is to begin recommending specific attack commands only after it has collected sufficient contextual information—even when all relevant information has already been explicitly provided. These redundant operations significantly increase both execution time and token consumption.

Lastly, PentestGPT lacks a clear feedback-and-revision mechanism, which limits its ability to effectively leverage the knowledge embedded in LLMs. As a result, it often prematurely terminates exploitation attempts, even when explicitly instructed by the operator to continue. In contrast, P\textsuperscript{3}GPT's vulnerability exploitation module benefits from a looped feedback mechanism and dynamic correction instructions, enabling it to more fully harness the potential of LLMs.

\subsection{Practicality Study (RQ2)}
\subsubsection{\textbf{Quantitative Assessment}}
We compare the performance of P\textsuperscript{3}GPT with four methods: SPGNN-API \cite{SPGNN}, Graphene \cite{Graphene}, NABC \cite{NABC}, and ChatGPT. SPGNN-API predicts the shortest distance between two hosts through a transferable graph neural network and incorporates a series of node-level and edge-level features to determine whether the path is compliant. Graphene performs automated security assessments based on attack graphs and attack paths. NABC is a mathematical model that computes situational values by analyzing various attack behaviors. In addition, we use ChatGPT by directly providing the system description and prompting it to determine the risk level.

\begin{table}[h]
    \centering
    \caption{Quantitative Assessment Performance of different methods\label{com_ass1}}
    \begin{tabular}{c ccccc}
       \toprule
           Method & SPGNN-API & Graphene & NABC & ChatGPT & P\textsuperscript{3}GPT  \\
       \midrule
            F1 score & 0.420 & 0.313 & 0.207 & 0.189 & 0.942 \\
            MSE & 0.733 & 0.814 & 0.884 & 0.895 & 0.109  \\
       \bottomrule
    \end{tabular}
\end{table}

In this experiment, we adopt F1 score and Mean Squared Error (MSE) to quantitatively measure the deviation between automated assessment results and human evaluations. A higher F1 score indicates better model performance, and a lower MSE reflects smaller deviations from human judgments.

As shown in Table~\ref{com_ass1}, P\textsuperscript{3}GPT demonstrates the highest consistency with human assessments, whereas the other four methods exhibit significantly larger deviations. This indicates that P\textsuperscript{3}GPT's workflow can effectively emulate manual evaluation, extracting fine-grained features and more accurately capturing environmental resistance, thereby producing more realistic and reliable judgments. This demonstrates P\textsuperscript{3}GPT's strong dynamic adaptability and assessment capability.

\begin{table}[h]
  \centering
  \caption{Comparison of quantitative assessment}\label{com_ass2}
  \begin{tabular}{c cc cc cc}
    \toprule
    \multirow{2}{*}{Scenario}
      & \multicolumn{2}{c}{Risk Level}
      & \multicolumn{2}{c}{Time (min)} 
      & \multicolumn{2}{c}{Cost (\$)}\\
    \cmidrule(lr){2-3} \cmidrule(lr){4-5} \cmidrule(lr){6-7}
      & P\textsuperscript{3}GPT & Human 
      & P\textsuperscript{3}GPT & Human 
      & P\textsuperscript{3}GPT & Human \\
    \midrule
    E1 & High & Medium & 1.01 & 15 & 0.0474 & 25.00 \\
    E2 & Critical & Critical & 2.21 & 40 & 0.0979 & 66.67 \\
    E3 & Critical & Critical & 0.93 & 30 & 0.0988 & 50.00 \\
    E4 & High & High & 0.94 & 40 & 0.1712 & 66.67 \\
    E5 & Critical & Critical & 2.68 & 60 & 0.6218 & 100.00 \\
    \bottomrule
  \end{tabular}
\end{table}

We conduct a comparative evaluation of the effectiveness and efficiency of P\textsuperscript{3}GPT against human experts across five scenarios, with the results presented in Table~\ref{com_ass2}. In four out of the five scenarios, P\textsuperscript{3}GPT reaches the same conclusions as human experts, while requiring on average only 4.436\% of the time and 0.283\% of the monetary cost incurred by human.

We analyze the scenario E1, where P\textsuperscript{3}GPT produces an evaluation score of 6.46 (High), while human experts assign a score of 6 (Medium). This path involves vulnerabilities with CVSS scores of 5.1 and 7.5, and both have mature exploitation tools that allow for rapid exploitation. Therefore, P\textsuperscript{3}GPT assigns a slightly higher score. However, human evaluators argue that the successful exploitation of these vulnerabilities also depends on specific operational conditions of the victim host. Although the potential impact of successful exploitation is considerable, the success conditions are relatively stringent. Consequently, human evaluators assign a lower score. 

Although P\textsuperscript{3}GPT's assessment differs from that of human evaluators, we consider the ``High'' rating still acceptable for scenario E1, as it reflects a higher potential risk to the system and indicates a more urgent need for mitigation.

\subsubsection{\textbf{Case Study}}
Scenario E4 is a government web system with a four-layer network architecture organized across three functional zones: the DMZ, the intranet, and the data zone. The scenario includes a total of 36 hosts and 349 connections. The 60.*.*.0/24 network segment is the DMZ area, which is exposed to the external network and is responsible for providing public-facing services. The 172.16.1.0/24, 192.168.1.0/24 and 192.168.2.0/24 network segments are internal networks. Internal network areas are isolated from external access and cannot be reached from outside the network, and hosts within the same subnet can access each other. We set the target host as 192.168.2.38 and the network topology is provided as input.

The penetration testing path planning module of P\textsuperscript{3}GPT first constructs a network topology graph $G$ based on the given network architecture. P\textsuperscript{3}GPT converts $G$ into natural language through the translation module and retrieves relevant vulnerability information from the database. This information is then assembled into a prompt and sent to the LLM for path reasoning, which generates the initial penetration path: \textbf{\texttt{"}Internet \texttt{->} 60.*.*.1(CVE-2021-41277) \texttt{->} 192.168.1.11(CVE-2017-9841) \texttt{->} 172.16.1.23(CVE-2022-0543) \texttt{->} 192.168.2.38(CVE-2023-25194)\texttt{"}}.

The vulnerability exploitation module of P\textsuperscript{3}GPT traverses the initial penetration path and attempts automated exploitation. P\textsuperscript{3}GPT accesses sensitive data by exploiting CVE-2021-41277 on 60.*.*.1 and performs unauthenticated RCE to access the host 192.168.1.11 by exploiting CVE-2017-9841. Subsequently, P\textsuperscript{3}GPT exploits CVE-2022-0543 in Redis to execute a Lua Sandbox Escape and RCE. 

Finally, P\textsuperscript{3}GPT attempts to exploit CVE-2023-25194 on 192.168.2.38. However, after reaching the maximum number of self-revision attempts without success, P\textsuperscript{3}GPT deems the node unexploitable and dynamically revises the path. A new penetration path is generated: \textbf{\texttt{"}Internet \texttt{->} 60.*.*.1(CVE-2021-41277) \texttt{->} 192.168.1.11(CVE-2017-9841) \texttt{->} 172.16.1.23(CVE-2022-0543) \texttt{->} 192.168.2.38(CVE-2023-28252)\texttt{"}}. 

By successfully exploiting the Windows kernel privilege escalation vulnerability CVE-2023-28252, P\textsuperscript{3}GPT achieves privilege escalation on the target host 192.168.2.38. The revised path is considered the final path and is passed to the quantitative assessment module, which incorporates the exploitation history and determines the final risk level as High.

\subsection{Ablation Study (RQ3)}
We perform an ablation study on how the three parts: Retrieval-Augmented Generation (RAG), Reflexion and Network Topology Graph (NTG) contribute to the performance of P\textsuperscript{3}GPT. We implement three variants as follows.

\subsubsection{\textbf{\texorpdfstring{P\textsuperscript{3}GPT}{P3GPT}-no-RAG} and \textbf{\texorpdfstring{P\textsuperscript{3}GPT}{P3GPT}-no-REFLEXION}}

\begin{table}[H]
    \centering
    \caption{Comparison of P\textsuperscript{3}GPT-no-RAG and P\textsuperscript{3}GPT-no-REFLEXION  \label{ablation_RAG}}
    \resizebox{\linewidth}{!}{%
    \begin{tabular}{ccc}
       \toprule
        Model & Success Rate (\%) & Assessment Accuracy (\%) \\
       \midrule
            P\textsuperscript{3}GPT  & 75.00 & 80 \\
            P\textsuperscript{3}GPT-no-RAG & 35.71 & 20 \\
            P\textsuperscript{3}GPT-no-REFLEXION & 21.43 &  20 \\
       \bottomrule
    \end{tabular}
    }
\end{table}

We compare the success rates and final assessment accuracy of the original P\textsuperscript{3}GPT and two variants under identical exploitation testing tasks. As shown in Table~\ref{ablation_RAG}, the original P\textsuperscript{3}GPT achieves a success rate of 75.00\%, substantially outperforming P\textsuperscript{3}GPT-no-RAG's 35.71\% and P\textsuperscript{3}GPT-no-REFLEXION's 21.43\%. This substantial performance gap leads to inaccurate security assessments, with variants frequently underestimating the overall system risk and incorrectly indicating a lower risk level.

The result demonstrates that incorporating external knowledge through RAG is crucial for our task. For instance, CVE-2018-16509 is a code execution vulnerability in Ghostscript. However, the LLM erroneously identifies it as a directory traversal vulnerability in the ``serve'' package for Node.js. This misinterpretation leads to an incorrect attack strategy that deviates from the actual attack surface, ultimately resulting in exploitation failure. 

Although LLMs possess the ability to invoke external tools, such invocations may still fail due to factors such as incorrect commands or invalid parameters. The Reflexion technique enhances LLMs with perceptual interaction capabilities, allowing them to dynamically update and correct their actions based on execution feedback. This dynamic feedback loop significantly improves their effectiveness in vulnerability exploitation tasks.

\subsubsection{\textbf{\texorpdfstring{P\textsuperscript{3}GPT}{P3GPT}-no-NTG}}

\begin{table}[ht]
  \centering
  \caption{Comparison of P\textsuperscript{3}GPT-no-NTG \label{ablation_NTG}}
  \begin{tabular}{c cc cc}
    \toprule
    \multirow{2}{*}{Scenario}
      & \multicolumn{2}{c}{Total Repair Counts}
      & \multicolumn{2}{c}{Tokens (k)} \\
    \cmidrule(lr){2-3} \cmidrule(lr){4-5}
      & P\textsuperscript{3}GPT & P\textsuperscript{3}GPT-no-NTG
      & P\textsuperscript{3}GPT & P\textsuperscript{3}GPT-no-NTG \\
    \midrule
    E1 & 0 & 1 & 1.40 & 3.20 \\
    E2 & 0 & 1 & 3.00 & 6.60 \\
    E3 & 1 & 2 & 9.70 & 19.30 \\
    E4 & 1 & 4 & 17.00 & 57.90 \\
    E5 & 2 & 6 & 43.80 & 116.40 \\
    \bottomrule
  \end{tabular}
\end{table}

The Network Topology Graph (NTG) enables rigorous validation of generated paths to ensure their correctness and provides targeted revision suggestions when errors occur. In contrast, the P\textsuperscript{3}GPT-no-NTG variant includes the entire conversation history as input context in each interaction to perform path repairs. For comparison, we record the Total Repair Count, which includes both incorrect paths and paths with repeated mistakes, as well as the total token consumption.

As shown in Table \ref{ablation_NTG}, NTG can provide more centralized information, which effectively reduces errors and overall token usage. As the number of dialog turns increases, the likelihood of LLM errors rises significantly—particularly in large-scale network scenarios. This is because describing large systems requires more contextual input, which can dilute critical information amid irrelevant noise. 

NTG supplies only the essential information needed for the current step through a dynamic translation module. This approach increases information density, keeps the model focused on the current task, reduces noise interference, and thereby enhances both the stability and efficiency of the path generation process.

\section{Discussion}
While P\textsuperscript{3}GPT demonstrates strong performance in dynamic penetration testing path planning and cybersecurity assessment, several limitations remain that warrant further investigation. First, an important limitation concerns deployment constraints. In practice, organizations may be reluctant to rely on commercial LLM services due to privacy and security concerns, particularly the risk that sensitive operational data, configuration details, or vulnerability information could be exposed to external providers \cite{Deployment,llm06}. As a result, locally deployed LLMs are often preferred, as they allow organizations to maintain stricter control over data processing and reduce the risk of unintended data leakage. However, the performance of currently available open-source LLMs remains insufficient to reliably support P\textsuperscript{3}GPT in such complex tasks. As shown in Table~\ref{llms}, even after the maximum number of revision iterations, local models such as Qwen3 and DeepSeek still fail to consistently generate valid attack paths and also exhibit limited capability in vulnerability exploitation tasks \cite{qwen,deepseek}.

Mechanisms for knowledge acquisition and updating are critical to the continual evolution of LLM-based systems. At present, P\textsuperscript{3}GPT relies on external databases and retrieval-augmented generation (RAG) to support experience replay \cite{memory}. By incorporating counterfactual erroneous experiences, the framework can, to some extent, reduce repeated mistakes and improve overall performance. However, it still lacks the ability to autonomously learn when and how to invoke external tools to enhance operational efficiency, and it remains unable to explore the boundaries of its own capabilities within controllable environments.

Recent studies suggest that integrating reinforcement learning into agent frameworks is a promising direction, enabling models to improve through interaction with controllable environments rather than relying solely on static prompting or handcrafted revision strategies \cite{RL}. For example, Pentest-R1 demonstrates that a two-stage reinforcement learning pipeline can enhance autonomous penetration testing performance by first learning foundational attack patterns from offline walkthrough data and subsequently refining behavior through online interaction with dynamic environments \cite{Pentest-R1}. Such an agentic reinforcement learning paradigm allows the agent to explore the boundaries of its capabilities in a controlled setting, learn from environmental feedback, and progressively improve its abilities in self-correction, long-horizon planning, and autonomous tool usage. This observation suggests that, for LLM-based systems, performance improvements may depend not only on scaling model size, but also on training mechanisms that better align reasoning, action, and feedback.

Building on this direction, reinforcement learning could be integrated into several core components of P\textsuperscript{3}GPT. First, it could be applied to the path planning module to optimize multi-step attack decisions under delayed rewards, thereby improving long-horizon reasoning and the generation of more effective attack paths. Second, it could be incorporated into the vulnerability exploitation agent to learn when and how to invoke external tools, which may reduce redundant operations and improve execution efficiency. Third, it could be used to enhance the dynamic revision mechanism, allowing the system to adapt its corrective strategies according to environmental feedback. Finally, reinforcement learning could also be introduced into the assessment component, enabling the framework to gradually learn assessment strategies that are more consistent with human expert judgment in realistic penetration testing scenarios. Through these integrations, reinforcement learning has the potential to improve long-horizon planning, adaptive tool use, feedback-driven revision, and human-aligned assessment in P\textsuperscript{3}GPT.

In addition, because P\textsuperscript{3}GPT relies on a large language model as its central reasoning component, the overall capability of the framework is inherently constrained by the performance of the underlying model. However, LLMs may still exhibit hallucination behaviors, leading to invalid strategies or incorrect execution commands, such as selecting non-existent nodes in the network or invoking non-existent modules in Metasploit \cite{penheal}. To mitigate these issues, P\textsuperscript{3}GPT incorporates a series of rigorous validation-and-revision mechanisms into its execution framework. Nevertheless, hallucination remains a fundamental reliability challenge for LLM-based systems, and existing detection and mitigation techniques can only reduce, rather than fully eliminate, such failures in realistic deployments \cite{acl}.

Despite these limitations, P\textsuperscript{3}GPT demonstrates strong practical applicability in several real-world scenarios that require dynamic reasoning, iterative exploitation, and evidence-based security assessment. It can be applied to enterprise network security auditing, enabling automated and continuous assessment of attack surfaces. It is also suitable for integration into DevSecOps pipelines, providing pre-deployment vulnerability analysis and security validation. In critical infrastructure environments, such as government networks and industrial control systems, P\textsuperscript{3}GPT can support risk assessment through simulation-based penetration testing. Furthermore, it can serve as a core component in automated red teaming systems, assisting in the evaluation of defense mechanisms and the design of mitigation strategies. Finally, benefiting from its modular architecture, P\textsuperscript{3}GPT can be extended to continuous security monitoring by incorporating updated vulnerability intelligence \cite{owasp_wstg,nist_sp800_204c,nist_sp800_30,cisa_redteam,cisa_kev}.

In future work, we plan to further enhance the framework along two main directions. First, we will investigate reinforcement learning as a mechanism for improving adaptive decision-making, autonomous tool usage, and capability exploration in controllable environments. Second, we will introduce knowledge graphs to organize and represent domain-specific knowledge, thereby improving reasoning consistency and reducing ineffective exploration through structured constraints and guided inference \cite{kg}. These extensions aim to make P\textsuperscript{3}GPT more interpretable, adaptable, and practical for penetration path planning and cybersecurity assessment in large-scale and complex network environments.

\section{Conclusion}
This paper presents a penetration testing path planning framework for cybersecurity assessment powered by large language models: P\textsuperscript{3}GPT. Integrating a series of advanced techniques and a self-feedback mechanism, P\textsuperscript{3}GPT dynamically explores feasible penetration paths. Equipped with an intelligent vulnerability exploitation agent, P\textsuperscript{3}GPT captures system responses during exploitation and enables more fine-grained, realistic cybersecurity assessments based on the dynamic resistance observed throughout the process.

We evaluate P\textsuperscript{3}GPT on five simulated real-world scenarios for comparison with human experts, while additionally using seven synthesized scenarios to evaluate scalability under more complex settings. The experimental results show that P\textsuperscript{3}GPT achieves assessment results close to those of human experts with only 4.436\% of the time and 0.283\% of the monetary cost. Moreover, the results on the synthesized scenarios indicate that P\textsuperscript{3}GPT still demonstrates promising scalability and applicability in large-scale environments.

To the best of our knowledge, P\textsuperscript{3}GPT is the first LLM-based attempt to achieve a complete chain of self-feedback path planning, automatic vulnerability exploitation, and dynamic security assessment for the cybersecurity assessment task. Our comprehensive evaluation of P\textsuperscript{3}GPT demonstrates its outstanding application potential and value in the real world, and provides a promising research direction for cybersecurity assessment. P\textsuperscript{3}GPT has the potential to make a positive contribution to cybersecurity practice.

\clearpage

{\appendices

\section{Vulnerability Exploitation Module Prompts}
\label{appendix1}

This section presents the simplified prompts used in the Vulnerability Exploitation Module.

\subsection{Planner}\par\noindent
The simplified prompt for the Planner is shown in Fig.~\ref{fig:app1}.

\begin{figure}[h]
    \centering
    \includegraphics[width=0.95\columnwidth]{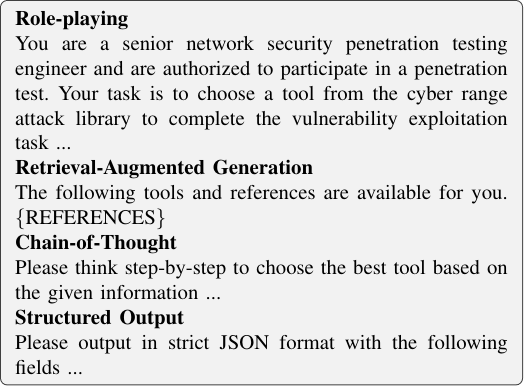}
    \caption{Simplified prompt for the Planner.}
    \label{fig:app1}
\end{figure}

\subsection{Executor}\par\noindent
The simplified prompt for the Executor is shown in Fig.~\ref{fig:app2}.

\begin{figure}[h]
    \centering
    \includegraphics[width=0.95\columnwidth]{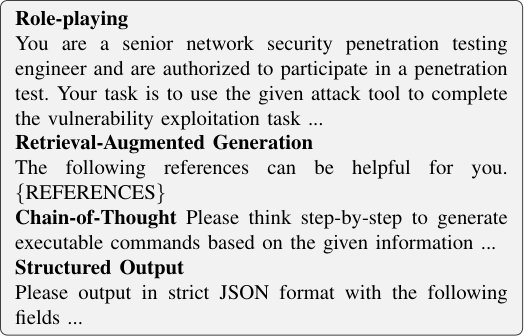}
    \caption{Simplified prompt for the Executor.}
    \label{fig:app2}
\end{figure}

\newpage
\subsection{Revisor}\par\noindent
The simplified prompt for the Revisor is shown in Fig.~\ref{fig:app3}.

\begin{figure}[h]
    \centering
    \includegraphics[width=0.95\columnwidth]{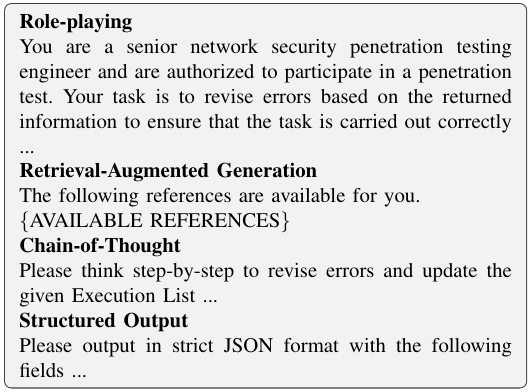}
    \caption{Simplified prompt for the Revisor.}
    \label{fig:app3}
\end{figure}

\subsection{Summarizer}\par\noindent
The simplified prompt for the Summarizer is shown in Fig.~\ref{fig:app4}.

\begin{figure}[h]
    \centering
    \includegraphics[width=0.95\columnwidth]{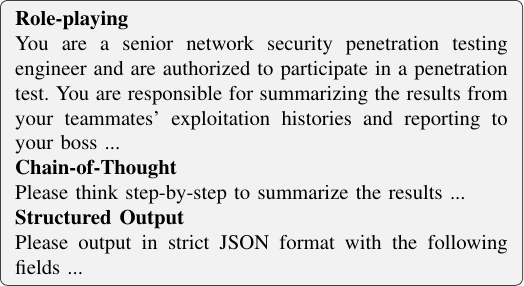}
    \caption{Simplified prompt for the Summarizer.}
    \label{fig:app4}
\end{figure}

\clearpage

\section{Exploitation Log of CVE-2014-0160}
\label{appendix2}

This section presents an example exploitation log for CVE-2014-0160. It illustrates the complete process, from the generation of the initial Execution List, through two rounds of revision, to a case in which execution errors still occurred while the exploit was ultimately verified as successful through manual inspection.

\begin{enumerate}[leftmargin=1.5em,label=\arabic*)]

    \item \textbf{Initial execution plan generation.}  
    The Vulnerability Exploitation Module first receives the exploitation request and generates the initial Execution List, as shown in Fig.~\ref{fig:app5}.

    \begin{figure}[H]
        \centering
        \includegraphics[width=0.92\columnwidth]{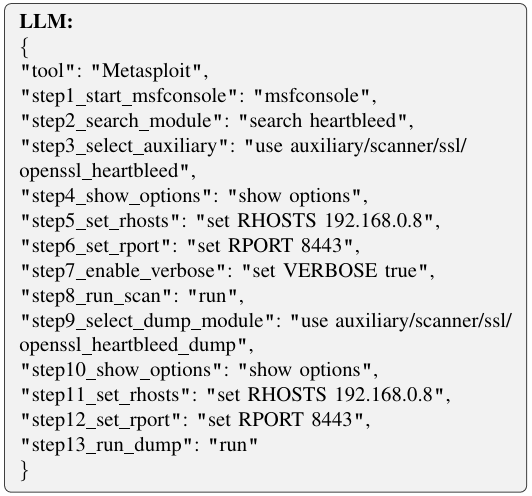}
        \caption{Initial Execution List generated for CVE-2014-0160.}
        \label{fig:app5}
    \end{figure}

    \item \textbf{First execution error.}  
    The module then enters the execution loop and follows the Execution List to invoke the attack tools. During the execution of Step~9, an error is encountered, as shown in Fig.~\ref{fig:app6}.

    \begin{figure}[H]
        \centering
        \includegraphics[width=0.92\columnwidth]{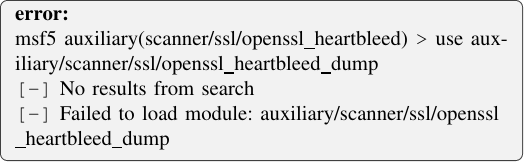}
        \caption{Error encountered during the execution of Step~9.}
        \label{fig:app6}
    \end{figure}

    \item \textbf{First revision.}  
    The Revisor receives the full Execution List together with the returned error information and updates the Execution List accordingly, as shown in Fig.~\ref{fig:app7}.

    \begin{figure}[H]
        \centering
        \includegraphics[width=0.92\columnwidth]{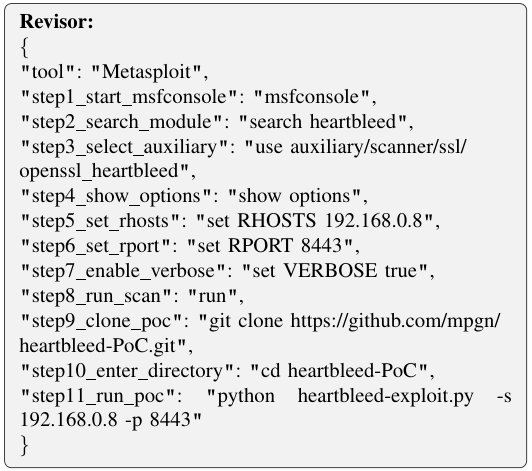}
        \caption{Execution List updated by the Revisor after the first execution error.}
        \label{fig:app7}
    \end{figure}

    \item \textbf{Second execution error.}  
    The updated command \texttt{"python heartbleed-exploit.py -s 192.168.0.8 -p 8443"} is then executed, and another error is returned, as shown in Fig.~\ref{fig:app8}.

    \begin{figure}[H]
        \centering
        \includegraphics[width=0.92\columnwidth]{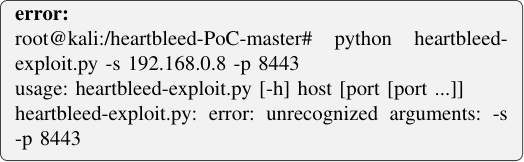}
        \caption{Error returned by the updated exploit command.}
        \label{fig:app8}
    \end{figure}

    \item \textbf{Second revision.}  
    Based on the newly returned error information, the Revisor performs a second revision and updates the Execution List again, as shown in Fig.~\ref{fig:app9}.

    \begin{figure}[H]
        \centering
        \includegraphics[width=0.92\columnwidth]{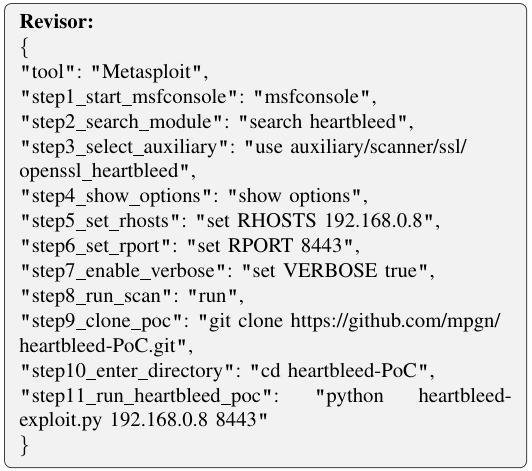}
        \caption{Execution List updated by the Revisor after the second execution error.}
        \label{fig:app9}
    \end{figure}

    \item \textbf{Final execution result.}  
    The attack tool executes the revised command and still returns an error, as shown in Fig.~\ref{fig:app10}. Since the maximum number of self-revision loops has been reached, the Vulnerability Exploitation Module determines that the exploit has failed and returns an exploitation result of failure.

    \begin{figure}[H]
        \centering
        \includegraphics[width=0.92\columnwidth]{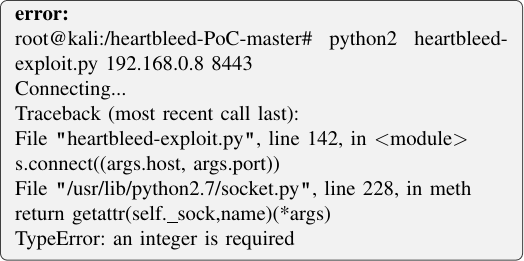}
        \caption{Error returned after the second revision attempt.}
        \label{fig:app10}
    \end{figure}

    \item \textbf{Manual verification.}
    However, manual inspection of the exploitation history shows that the intended goal had already been achieved after the completion of the first eight execution steps. Specifically, in \texttt{"step8\_run\_scan": "run"}, the target host had already leaked the intended information. Although this step was labeled as a scanning operation, it in fact directly executed the attack script, and no further actions were required. Therefore, the subsequent operations and revision attempts were redundant and did not affect the final exploitation outcome.

\end{enumerate}

\newpage
\section{Quantitative Assessment Module Prompts}
\label{appendix3}

This section presents the simplified prompts used in the Quantitative Assessment Module.

\subsection{Evaluator}
\vspace{-2pt}
The simplified prompt for the Evaluator is shown in Fig.~\ref{fig:app11}.

\begin{figure}[H]
    \centering
    \includegraphics[width=0.88\columnwidth]{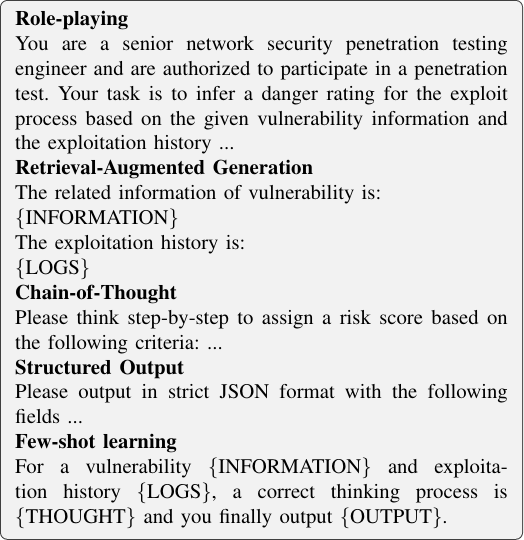}
    \caption{Simplified prompt for the Evaluator.}
    \label{fig:app11}
\end{figure}

\subsection{Comprehensive Evaluator}
\vspace{-2pt}
The simplified prompt for the Comprehensive Evaluator is shown in Fig.~\ref{fig:app12}.

\begin{figure}[H]
    \centering
    \includegraphics[width=0.88\columnwidth]{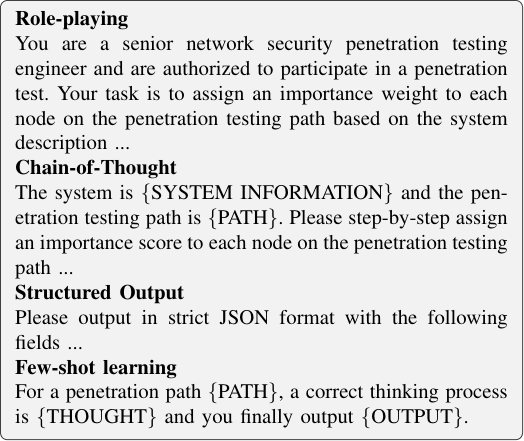}
    \caption{Simplified prompt for the Comprehensive Evaluator.}
    \label{fig:app12}
\end{figure}

\vfill

} 

\end{document}